\documentclass[11pt,a4paper]{article}
\usepackage[margin=24mm]{geometry}
\usepackage[T1]{fontenc}
\usepackage{lmodern}
\usepackage{amsmath,amssymb}
\usepackage{graphicx}
\usepackage{booktabs,array,tabularx,multirow}
\usepackage[font=small,labelfont=bf]{caption}
\usepackage{subcaption}
\usepackage{microtype}
\usepackage{enumitem}
\usepackage{algorithm}
\usepackage{algpseudocode}
\usepackage{xcolor}
\usepackage[numbers,sort&compress]{natbib}
\usepackage[hidelinks]{hyperref}
\usepackage{xurl}
\usepackage{float}
\usepackage{placeins}
\usepackage[capitalise,noabbrev]{cleveref}

\setlist{itemsep=1pt,topsep=3pt}
\newcommand{\DAPBP}{DAP-BP}
\newcommand{\cfg}[3]{(#1,#2,#3)}
\newcommand{\BPfive}{\ensuremath{B_5}}
\newcommand{\BPone}{\ensuremath{B_1}}


\title{Depth-Adaptive Parallel BP (DAP-BP):\\Quorum-Gated Quantum LDPC Decoding}
\author{Minghai Qin\\Western Digital Corporation\\\texttt{minghai.qin@wdc.com}}
\date{December 2026}

\begin{document}
\maketitle

\begin{abstract}
Relay-BP decodes quantum low-density parity-check (LDPC) and surface codes by relaying a single belief-propagation trajectory through a chain of disordered-memory legs until it has collected $M$ syndrome-consistent corrections. Its accuracy is bought with serial depth: Relay-BP-5 is more accurate than Relay-BP-1 but needs several times the iterations, and its decode time has a heavy tail. We propose depth-adaptive parallel BP (DAP-BP) decoding, which spends the budget on width instead of serial depth and adapts the depth to each syndrome. Its core is a fixed-depth configuration $(M,K,Q)$: $K$ independent Relay-BP trajectories each stop after $M$ corrections, and the decoder selects the lowest-weight correction among the first $Q$ trajectories that return one and cancels the rest. Depth adaptation then chooses $M$ per syndrome: early quorums are decided at $M=1$, while late quorums continue to a larger $M$ without using truth labels. Random first-leg memory strengths diversify lanes that otherwise return the same answer on short codes. We evaluate three bivariate-bicycle codes and a surface code with separate X/Z decoding or joint XYZ decoding. On BB144 with joint XYZ decoding at $p=0.3\%$, a fixed-depth setting reduces Relay-BP-1's logical error rate (LER) by 51\% within its mean critical-path iteration budget; another fixed setting reaches Relay-BP-5's LER with 80\% fewer mean iterations. At lower LER, adaptive depth adds a further gain on the same population: it matches the LER of the fastest fixed-depth setting at that accuracy with 64\% fewer mean iterations. On BB72 with joint XYZ decoding at $p=0.2\%$, random-$\gamma_0$ lanes reduce LER by 47\% relative to the best fixed setting within Relay-BP-1's iteration budget. In a cycle-level ASAP7 model, a BB144 setting with joint XYZ decoding at $p=0.3\%$ that has no higher LER than Relay-BP-5 has an 82\% lower 99th-percentile decode time than Relay-BP-5. On a measured batch-1 A100 kernel, a timed BB288 setting with separate X/Z decoding at $p=0.5\%$ reduces Relay-BP-1's LER by 75\% within its GPU time.
\end{abstract}

\section{Introduction}\label{sec:intro}

Quantum algorithms can offer super-polynomial speed-ups over the best known classical algorithms for some problems~\cite{Shor1994}. Large-scale fault-tolerant resource estimates, for example, assume physical error rates around 0.1\% and require billions of operations~\cite{GidneyEkera2021}. Quantum error correction (QEC) can bridge the gap between physical and application-level error rates~\cite{Shor1995,Steane1996,Terhal2015}. It encodes each logical qubit redundantly in many physical qubits and repeatedly measures parity checks, the stabilizers, whose outcomes, the \emph{syndrome}, reveal errors without disturbing the encoded information~\cite{Gottesman1997}. Under suitable noise and fault-tolerance assumptions, increasing the protection below threshold can suppress logical errors arbitrarily~\cite{AharonovBenOr1997,KnillLaflammeZurek1998}. Surface codes build on topological quantum codes~\cite{Kitaev2003,Dennis2002} and have circuit-level thresholds of order 1\%, depending on the noise model and decoder~\cite{Fowler2012}. A superconducting processor has demonstrated below-threshold surface-code memory at distance 7, with a logical error rate of 0.143\% per cycle~\cite{Google2025}. The overhead is substantial: a rotated surface-code patch uses about $2d^2$ physical qubits per logical qubit, including measurement qubits. Quantum low-density parity-check (LDPC) codes can encode many logical qubits in one block with sparse checks~\cite{BreuckmannEberhardt2021}. The bivariate-bicycle (BB) code $[[144,12,12]]$, for example, protects 12 logical qubits with 144 data qubits. Counting one measurement ancilla per stabilizer check brings the circuit to 288 physical qubits, whereas the surface code would need nearly 3,000 for the same error suppression at a physical error rate of 0.1\% under Bravyi et al.'s noise model~\cite{Bravyi2024}.

For continuous syndrome extraction, average decoding throughput must keep up with the syndrome stream to avoid a growing backlog~\cite{Battistel2023}; individual pipelined decodes can take longer than a cycle. A superconducting surface-code experiment used a 1.1~$\mu$s cycle~\cite{Google2025}; real-time decoding studies also target microsecond-scale cycles~\cite{Relay2025}. Short cycles and degenerate errors can prevent plain belief propagation (BP) from converging~\cite{Relay2025,GARI2026}, and plain matching does not directly handle general hypergraph faults~\cite{Relay2025}. Relay-BP~\cite{Relay2025} addresses these decoding challenges with an iterative method that keeps BP's locality: it runs BP with disordered memory strengths, relays the posterior of one BP ``leg'' into the next, and returns the lowest-weight syndrome-consistent correction found after a set number of convergences $M$. Several recent studies use Relay-BP as a baseline~\cite{TEMPO2026,BSD2026,FPGA2025,RingBP2026}.

Relay-BP has a single knob, and that knob is serial. Relay-BP-1 stops at the first correction; Relay-BP-5 compares five and is more accurate, but the legs run one after another. On the $[[144,12,12]]$ code at $p=0.3\%$ with separate X/Z decoding, Relay-BP-5 has a 42\% lower LER per round than Relay-BP-1 but needs 3.9 times the mean critical-path BP iterations, and its slowest decodes run to the leg cap. A real-time decoder pays for this serial depth twice: in mean latency and, more severely, in the tail it must be sized for.

Hardware with spare parallelism suggests trading depth for width. Some ensembles stop when a lane meets its criterion~\cite{NVIDIAGamma2026,GARI2026,GPUBPSF2026}; others collect all returns~\cite{TEMPO2026,AutDEC2025}. First-success racing can exclude a later, lower-weight correction. GARI evaluates first-success racing and suggests waiting for multiple convergences and selecting by likelihood~\cite{GARI2026}. WideBP stops after an iteration in which at least $q$ branches have converged and returns the least-cost candidate among the most-voted logical classes~\cite{WideBP2026}. \DAPBP{} instead uses an inner target $M$ for stateful Relay-BP trajectories and an outer quorum that admits exactly the first $Q$ successful returns, when available. The depth can adapt to each syndrome; diversity can come from random first-leg memory strengths rather than from pruning different faults. We characterise inner depth, width and quorum jointly, with $M$ and $Q$ adjustable at fixed provisioned width.

This paper proposes and characterises \emph{depth-adaptive parallel BP} (DAP-BP) decoding. Its core is a fixed-depth configuration $(M,K,Q)$: $K$ independent Relay-BP trajectories (lanes) decode the same syndrome; each stops after $M$ corrections; the decoder selects the lowest-weight correction among the first $Q$ lanes that return one and cancels the others. $M$ sets search depth per lane, $K$ sets hardware width, and $Q$ sets how many lane returns are awaited. We call this constant-$M$ policy \emph{fixed-depth \DAPBP{}}; \emph{advanced \DAPBP{}} adds per-syndrome adaptive depth, random-$\gamma_0$ first-leg lanes, or both. For hardware provisioned to support the desired depth, both $M$ and $Q$ can be runtime controls that trade accuracy for latency. A fixed $M$ still pays the same depth on every syndrome, although most syndromes are easy. DAP-BP therefore makes the depth adaptive: the lanes start at $M=1$, an easy syndrome is decided as soon as its first quorum arrives, and a hard syndrome, recognised causally because its quorum arrives late, lets the same lanes continue to a larger $M$, so deep search is paid only where it is needed. We also propose a second mechanism that proves useful on short codes. There the shared non-random-$\gamma_0$ first leg converges in almost every lane, so all $K$ lanes return copies of one answer and no quorum can help. \emph{Random-$\gamma_0$ lanes} keep a few lanes at the shared non-random $\gamma_0$ and draw it per lane for the others, so the lanes disagree already at $M=1$; the share of failures on which all non-random-$\gamma_0$ lanes agree predicts where this is needed.

\paragraph{Contributions.}
\begin{itemize}
\item \textbf{Two-level stopping on relay trajectories.} Fixed-depth \DAPBP{} combines a per-lane convergence target $M$ with an outer quorum $Q$ that admits the first successful returns and cancels the rest. On BB144 with joint XYZ decoding at $p=0.3\%$, fixed-depth settings lower Relay-BP-1's LER by 51\% within its mean iteration budget and reach Relay-BP-5's LER with 80\% fewer mean iterations (\cref{sec:fixed,sec:alg-front}).
\item \textbf{Causal per-syndrome depth adaptation.} The lanes start at $M=1$ and continue to $M_2$ only when their quorum arrives late, using no truth labels. On BB144 with joint XYZ decoding at $p=0.3\%$, adaptive depth matches the LER per round of fixed $(5,16,8)$, $3.55\times10^{-6}$, the fastest fixed-depth setting at that LER, with 64\% fewer mean critical-path iterations (\cref{sec:advanced,sec:alg-front}).
\item \textbf{Random-$\gamma_0$ lanes for short codes.} Varying the first-leg memory strength gives BB72 lanes different candidates where non-random-$\gamma_0$ lanes return copies of one answer. On BB72 with joint XYZ decoding at $p=0.2\%$, the mixed-lane configuration lowers LER by 47\% relative to the best fixed-depth setting within Relay-BP-1's iteration budget (\cref{sec:advanced,sec:adv-results}).
\item \textbf{Two hardware evaluations.} In the modelled ASAP7 cycle schedule, BB144 with joint XYZ decoding at $p=0.3\%$ reaches Relay-BP-5's LER with an 82\% lower 99th-percentile decode time. On an A100, where lanes share one device, a timed BB288 setting with separate X/Z decoding at $p=0.5\%$ lowers Relay-BP-1's LER by 75\% within its measured batch-1 GPU time; another setting reaches Relay-BP-5's LER 59\% faster (\cref{sec:hw}).
\end{itemize}

\Cref{sec:related} reviews related work, \cref{sec:method} defines fixed-depth and depth-adaptive \DAPBP{}, \cref{sec:setup} describes the experiments, \cref{sec:alg,sec:hw} report algorithmic and hardware results, and \cref{sec:discussion,sec:conclusion} discuss and conclude.

\section{Related work}\label{sec:related}

\paragraph{Relay-BP and direct extensions.} Relay-BP combines disordered-memory BP with sequential relaying of posterior information and selects the lowest-prior-weight correction after a prescribed number of convergences~\cite{Relay2025}. Its update rule builds on memory-based and exponentially weighted BP~\cite{Memory2022,EWA2025}. For the gross code, an FPGA implementation reports 24~ns per BP iteration~\cite{FPGA2025}. FPGA-tailored filtered OSD and clustering have been compared with Relay-BP~\cite{FPGATailored2026}, and RingBP evaluates a partially parallel design that folds code automorphisms into time in logic synthesis~\cite{RingBP2026}. Other work guides Relay-BP with local syndrome preprocessing, adds composite columns for slow low-weight faults, uses forced complementary-logical solves for post-selection, or tunes the initial memory strength~\cite{Preprocess2026,LowWeight2026,ForcedGap2026,GammaTune2026}. TEMPO-BP adapts each variable's memory strength by local feedback~\cite{TEMPO2026}, and dithered BP perturbs signs and priors instead~\cite{Dither2026}. These methods act at different stages of decoding. \DAPBP{} changes how parallel Relay-BP trajectories are stopped and compared.

\paragraph{Parallel ensembles and their stopping rules.} Automorphism ensembles decode transformed problems~\cite{AutDEC2025}; affine-subcode ensembles append independent check rows and vary the added syndrome coordinates~\cite{AffineSubcode2026}. BP-SF uses oscillating bits to generate modified syndromes~\cite{BPSF2026}; a GPU implementation races the trials~\cite{GPUBPSF2026}. GARI runs 24 randomly scheduled min-sum instances on a rewired correlated graph for BB144, stops at the first convergence and breaks ties by likelihood. It also proposes waiting for several convergences and choosing the most likely solution, without evaluating that rule~\cite{GARI2026}. NVIDIA's Relay-BP implementation races $\gamma$ lanes and stops when the first lane meets its stopping criterion, with \texttt{NConv} counting convergences inside one lane~\cite{NVIDIAGamma2026}; its task-graph ensemble example shows cancellation and deadline-based joins~\cite{NVIDIAQEC2026}. The TEMPO-BP ensemble collects all members' returns within per-member caps~\cite{TEMPO2026}. WideBP diversifies single-pass branches by pruning different degenerate faults. It stops after the iteration in which at least $q$ branches have converged, includes all convergences from that iteration in the vote, and selects the most-voted logical class with minimum-cost tie breaking~\cite{WideBP2026}. In the comparison in \cref{tab:ensembles}, \DAPBP{} combines an inner convergence target $M$ on stateful Relay-BP lanes with an outer quorum $Q$ of successful lane returns. It orders co-completions and admits exactly $Q$ when available. Adaptive depth and random first-leg memory strengths provide two further controls, and every $Q$ is replayed exactly from recorded cross-lane arrivals.

\begin{table}[t]
\centering\small
\setlength{\tabcolsep}{3pt}
\caption{Parallel BP ensembles for quantum LDPC codes: what a lane is, how deep it searches, when the ensemble stops and how it selects.}
\label{tab:ensembles}
\begin{tabularx}{\linewidth}{@{}l>{\raggedright\arraybackslash}X>{\raggedright\arraybackslash}X>{\raggedright\arraybackslash}X>{\raggedright\arraybackslash}Xl@{}}
\toprule
Method & Lane & Depth inside a lane & Cross-lane stop & Selection & Stop swept\\
\midrule
NVIDIA $\gamma$ ensemble~\cite{NVIDIAGamma2026} & Relay-BP, per-lane $\gamma$ & \texttt{NConv} in a lane & first lane meeting criterion & lowest weight & no\\
AutDEC~\cite{AutDEC2025} & BP / BP-OSD on automorphisms & single pass & collect valid returns & most probable & no\\
GARI~\cite{GARI2026} & min-sum on rewired XYZ graph & single pass & first convergence & most likely of ties & no\\
TEMPO ensemble~\cite{TEMPO2026} & TEMPO-BP, capped & single adaptive run & all lanes & most probable & width only\\
WideBP~\cite{WideBP2026} & min-sum on pruned graph & single pass & iteration with $\ge q$ converged & most-voted class; minimum-cost ties & $q=1$--10\\
\textbf{\DAPBP{} (this work)} & \textbf{Relay-BP trajectory, random $\gamma_0$} & \textbf{$M$ convergences, adaptive per syndrome} & \textbf{$Q$-th lane return} & \textbf{lowest weight} & \textbf{all $M,K,Q$}\\
\bottomrule
\end{tabularx}
\end{table}

\paragraph{Correlation-aware decoding.} Joint XYZ decoding captures the correlations of $Y$ faults at the cost of a larger graph with many short cycles~\cite{Relay2025,GARI2026}. GARI removes the $Y$-induced 4-cycles by graph augmentation~\cite{GARI2026}. Bayesian sector decoupling uses witness BP from the other sector to reweight the priors of a split primary decoder~\cite{BSD2026}. This reweighting acts before the primary decode.

\paragraph{Search, hybrid and learned decoders.} Ordered statistics, localised statistics and ordered Tanner forests augment BP with post-processing or guided search~\cite{OSD2020,LSD2025,OTF2026}; ambiguity clustering partitions the problem after BP~\cite{AC2025}. Guided decimation interleaves BP with variable fixing and branching~\cite{GDG2024}, and beam search explores constrained paths~\cite{BeamSearch2026}. Tesseract~\cite{Tesseract2025}, its BP-informed variant~\cite{BPTesseract2026}, and a telescoping BP--Relay-BP--integer-programming decoder~\cite{Telescoping2026} have been evaluated on BB144. NVIDIA documents a GPU implementation of jittered OSD beam search~\cite{NVIDIAQEC2026}. Cascade uses geometric convolution with code-specific structures~\cite{Cascade2026}; CoDecoder routes low-confidence shots from a neural front end to a fallback such as Relay-BP~\cite{CoDecoder2026}. Transformers and graph networks have also been trained for BB codes~\cite{Transformer2026,Astra2024,QuBA2026}. For the surface code, software matching achieves high throughput~\cite{SparseBlossom2025}, and accelerator studies evaluate matching and clustering at real-time rates~\cite{MicroBlossom2025,CollisionClustering2025,LCD2025}. Neural decoding and high-throughput neural pre-decoding have also been demonstrated~\cite{AlphaQubit2025,NVIDIAPredecoder2026}; device-side pre-decoding throughput does not measure end-to-end latency.

\section{Method}\label{sec:method}

\subsection{Relay-BP trajectories and candidates}

A decoder receives a syndrome $s$, a check matrix $H$ and error priors $\pi_j$ from the detector error model. A correction $e$ is valid when $He=s \pmod 2$, and its weight is
\begin{equation}
w(e)=\sum_j e_j \log\frac{1-\pi_j}{\pi_j}.
\end{equation}
A Relay-BP trajectory relays marginals between BP legs and uses disordered memory strengths~\cite{Relay2025}. In the configuration used here, the first leg starts at its assigned $\gamma_0$, and each later leg starts from the previous leg's marginals and draws a fresh memory strength per variable from a uniform law. Each leg that converges to a valid correction contributes a \emph{candidate}. A trajectory \emph{completes} when it has collected $M$ candidates or reaches its leg cap, and returns its lowest-weight candidate (earliest leg on ties). It is \emph{successful} if it returns at least one candidate; success does not imply a correct logical prediction. Let $T_i$ be the BP iteration at which trajectory $i$ completes. Relay-BP-$M$ is a single trajectory with target $M$ in our experiments.

\subsection{Fixed-depth \DAPBP{}: quorum-gated selection}\label{sec:fixed}

\begin{figure}[t]
\begin{algorithm}[H]
\captionsetup{hypcap=false}
\caption{\DAPBP{} quorum-gated selection for one decode.}\label{alg:mkq}
\begin{algorithmic}[1]
\Require syndrome $s$, priors, control values $M$, $K$, $1\le Q\le K$
\State launch trajectories $i=1,\dots,K$ in parallel with independent memory-strength sequences; each stops after $M$ valid candidates or at its leg cap
\State $\mathcal{A}\gets\emptyset$ \Comment{admitted successful trajectories}
\While{$|\mathcal{A}|<Q$ and some trajectory is still running}
  \State wait for the next completion, in the order of $(T_i,i)$
  \If{trajectory $i$ returned a candidate $\hat e_i$}
    \State append $i$ to $\mathcal{A}$
  \EndIf
\EndWhile
\State $D\gets$ time of the last completion processed; cancel all running trajectories
\State \Return $\arg\min_{i\in\mathcal{A}} \bigl(w(\hat e_i), i\bigr)$ at time $D$, or failure if $\mathcal{A}=\emptyset$
\end{algorithmic}
\end{algorithm}
\vspace{0.6\baselineskip}
\centering
\includegraphics[width=0.95\linewidth]{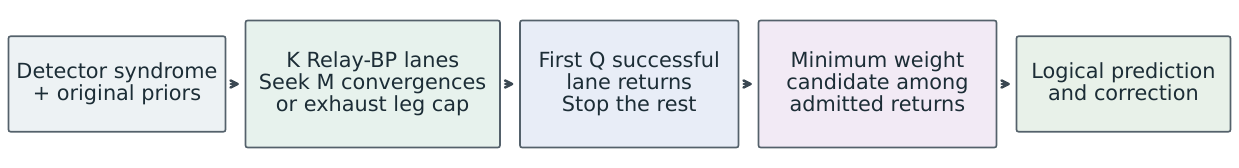}
\caption{Fixed-depth \DAPBP{} flow. The $K$ Relay-BP lanes seek $M$ valid convergences or exhaust the leg cap. The first $Q$ successful lane returns are admitted, unused lanes are cancelled and the minimum-weight candidate determines the logical prediction and correction. If fewer than $Q$ lanes succeed, the decoder waits for all $K$ and selects among available returns; no candidate means failure. $Q=K$ waits for all lanes, while $Q<K$ permits early cancellation.}
\label{fig:policy}
\end{figure}

\Cref{alg:mkq,fig:policy} define the policy. $K$ trajectories with independent later-leg memory-strength sequences decode the same syndrome. Successful completions are ordered by $(T_i,i)$. If at least $Q$ trajectories succeed, exactly the first $Q$ are admitted, the decision is taken at the $Q$-th arrival and the remaining lanes are cancelled; otherwise the decoder waits for all $K$ and admits every success. The output is the minimum-weight admitted candidate. $Q=1$ is first-success racing and $Q=K$ waits for all lanes.

The three knobs act on different costs. $M$ sets how much each lane searches, $K$ how many independent searches exist and therefore the number of BP engines, and $Q$ how many answers are compared before deciding. With the lane state sized for a supported maximum depth, both $M$ and $Q$ can be controlled at runtime: $M$ trades per-lane depth for accuracy, while $Q$ trades the number of lane returns awaited for accuracy. Adaptive $M$ additionally needs an arrival-time comparator and a threshold register. The latency of a shot depends on the $Q$-th successful arrival, while the admitted candidates provide alternatives for minimum-weight selection.

\subsection{Depth adaptation and lane diversity}\label{sec:advanced}

\paragraph{Adaptive depth.} Deep settings ($M=5$) are accurate but pay their depth on every syndrome, while most syndromes are already decided correctly at $M=1$. Adaptive depth runs the lanes at $M=1$; if the $Q$-th first candidate arrives before a threshold $\theta$, the syndrome is treated as easy and decided immediately; otherwise it is treated as hard and the same lanes continue to $M_2$ candidates. Lanes keep relaying after returning their first candidate, so a hard syndrome continues from each lane's current state and deepening repeats no work. If fewer than $Q$ lanes succeed at $M=1$, the stage-1 arrival is the last lane's completion, as in \cref{alg:mkq}. The threshold $\theta$ is chosen from the empirical distribution of stage-1 quorum arrival times, without truth labels, to target a fixed escalation fraction: AD20 uses the smallest integer $\theta$ for which at most 20\% of decodes have their quorum arrive at or after $\theta$, and continues those to $M_2=5$. Here 20 specifies the target fraction deepened, whereas $M_2$ specifies the target depth; ties in integer arrival times can make the realized fraction slightly smaller. In separate X/Z decoding each basis makes this decision independently.

\paragraph{Random-$\gamma_0$ lane diversity.} Lanes with non-random $\gamma_0$ share the same first leg (but still draw random strengths in later legs), so when it converges they return the same candidate and width alone cannot help. The offline \emph{lane-agreement share} measures how often these lanes agree on a wrong answer among Relay-BP-1 failures; a high share identifies codes that need first-leg diversity. Random-$\gamma_0$ lanes draw $\gamma_0$ independently from the code's wide later-leg law, while the other lanes keep the shared non-random $\gamma_0$. We score mixes of 16, 8, 4, 2 and 0 non-random-$\gamma_0$ lanes with the rest random; configuration C2 uses $M=1$, $K=16$, $Q=11$, 2 non-random-$\gamma_0$ and 14 random-$\gamma_0$ lanes. Non-random-$\gamma_0$ lanes fill the quorum quickly, while random-$\gamma_0$ lanes can contribute different first-leg candidates.

\begin{figure}[!t]
\centering
\includegraphics[width=\linewidth]{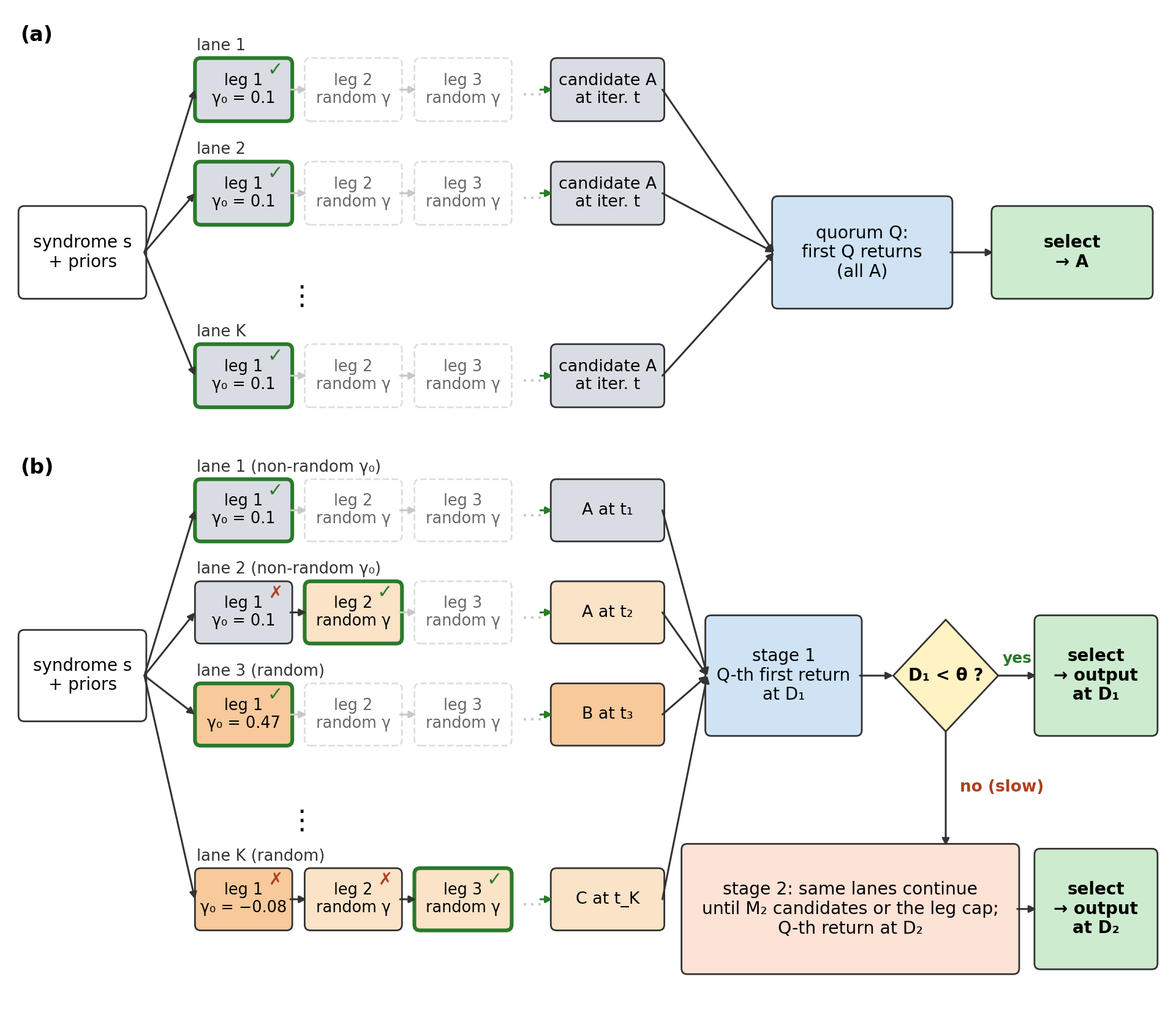}
\caption{Two dataflows. (a) Fixed-depth \DAPBP{} with non-random first-leg $\gamma_0$: every lane starts from the same syndrome and priors, so a convergent first leg returns candidate A in every lane; the first $Q$ returns are then copies of A. Later legs draw random strengths (faded dashed boxes show legs not run). In the illustrated BB72 case the shared first leg converges for 99.7\% of lanes. (b) Depth-adaptive \DAPBP{} with a mix of non-random and random first-leg $\gamma_0$ lanes: different first-leg candidates can reach the stage-1 quorum at critical iteration $D_1$. If $D_1<\theta$, select immediately; otherwise the same lanes continue toward $M_2$ candidates or the leg cap and the stage-2 quorum decides at $D_2$. Green outlines mark convergences; crosses mark failed legs. The threshold $\theta$ is set from arrival times, not truth labels.}
\label{fig:dataflow}
\end{figure}

\Cref{fig:dataflow} contrasts the shared first-leg candidate in fixed-depth, non-random-$\gamma_0$ lanes with an example that mixes first-leg strengths and continues the same lanes to greater depth after a late quorum.

\section{Experimental setup}\label{sec:setup}

\paragraph{Codes, circuits and noise.} \Cref{tab:codes} summarizes the codes, detector models and Relay-BP settings. We use Choi memory circuits for both decoding modes, except for surface-code separate X/Z decoding at $p=0.1$--$0.3\%$, which pairs independent memory-X and memory-Z circuits. Noise is circuit-level depolarizing at the studied physical error rates.

\begin{table}[H]
\centering\small
\setlength{\tabcolsep}{4pt}
\caption{Codes, syndrome rounds $R$, detector error models and Relay-BP settings. Later legs draw memory strengths uniformly from the given interval.}
\label{tab:codes}
\begin{tabular}{lrllll}
\toprule
Code & $R$ & Separate model (X / Z) & Joint model & $\gamma_0$ & Later-leg $\gamma$\\
\midrule
BB72 $[[72,12,6]]$ & 6 & $288\times3961$ / $252\times2233$ & $504\times17928$ & 0.10 & $U[-0.20,0.80]$\\
BB144 $[[144,12,12]]$ & 12 & $1008\times12241$ / $936\times8785$ & $1872\times71280$ & 0.125 & $U[-0.24,0.66]$\\
BB288 $[[288,12,18]]$ & 18 & $2880\times33121$ / $2736\times26209$ & $5472\times213408$ & 0.125 & $U[-0.161,0.815]$\\
Surface $d=11$ & 11 & $720\times3632$ each & $1440\times26743$ & 0.35 & $U[-0.254,0.985]$\\
\bottomrule
\end{tabular}
\end{table}

\subsection{Decoding modes}

\emph{Separate X/Z decoding} splits the detector error model by basis; X and Z are decoded concurrently by their own \DAPBP{} policies, a shot fails if either basis is wrong, and the critical path of a shot is the maximum over the two bases. \emph{Joint XYZ decoding} decodes the unsplit model once, so a $Y$ fault is one error mechanism instead of two independent ones; a shot fails if any observable is wrong. Compact table labels ``sep'' and ``joint'' refer to separate X/Z decoding and joint XYZ decoding, respectively. The joint graph is larger, for BB144 $1872\times71280$ against $1008\times12241$ and $936\times8785$ for the two separate graphs.

\subsection{Latency models}\label{sec:latmodels}

\paragraph{Critical-path iterations.} With simultaneous starts, equal iteration speed and immediate cancellation, a decode ends at the deadline $D$ of \cref{alg:mkq}. For a configuration $c$ and $N$ saved shots, let $D_s(c)$ be the critical-path BP iterations needed to decode shot $s$. We report the mean $L(c)=N^{-1}\sum_{s=1}^{N}D_s(c)$ and the empirical 99th percentile of these per-shot iteration counts.

\paragraph{ASAP7 ASIC model.} A cycle-level replay of the same trajectories on a register-transfer-level schedule with one BP engine per lane counts BP cycles, relay-boundary cycles, fixed-point candidate scoring and one arbitration cycle. The model supplies only time: every ASAP7 LER comes from the software simulations, whose stored floating-point candidates are re-selected in the hardware's cycle order. Cycle counts are converted to time with ASAP7 slow-corner scenario clocks with a 25\% margin: 5.6~ns (BB) and 4.2~ns (surface) for separate lanes, 6.1~ns and 4.8~ns for joint lanes. For each code and noise rate we normalize both decoding modes to the joint Relay-BP-5 mean and p99 times when available, otherwise to separate Relay-BP-5; absolute modelled reference times for the main figure appear in \cref{tab:asap7} and all timed rates in \cref{tab:asap7-all}.

\paragraph{A100 GPU kernel.} Our CUDA kernel runs all $K$ lanes of one decode on one NVIDIA A100 with int32 fixed-point min-sum messages, quorum early exit and CUDA-graph replay. We report mean single-decode time measured on fresh samples. Where the timed samples' mean critical-path iterations differ from those of the accuracy study, we shift each measured mean to the accuracy study's mean iterations using the measured time per BP iteration at that width; BB288 and BB144 with joint XYZ decoding at $p=0.3\%$ use the measured means directly. Unlike the two models above, the lanes share one device.

\subsection{Study populations, metrics and baselines}

\paragraph{Populations and exact replay.} We study 23{} populations, each a (code, $p$, decoding mode) triple: 12{} with separate X/Z decoding and 11 with joint XYZ decoding (\cref{tab:inventory}). We score 93 fixed-depth settings per population: $M\in\{1,2,5\}$, $K\in\{1,2,4,8,16\}$ and every integer $Q\le K$. The minimum-weight advanced grid scores 2,880 parameter combinations per usual archive (5 non-random/random-$\gamma_0$ lane mixes, 9 quorums, 2 deeper targets, 32 arrival thresholds); BB72 with joint XYZ decoding at $p=0.3\%$ has 1,530 combinations.

\paragraph{Metrics.} The logical error rate (LER) per round is $e/(NR)$ for $e$ failed shots out of $N$, where a shot fails if any decoded observable is wrong. For comparison with other studies we use the error rate per logical observable per round $P_L$ of Cascade~\cite{Cascade2026}, obtained by inverting
\begin{equation}\label{eq:pl}
P_{\mathrm{shot}}=1-\Bigl(\tfrac{1+(1-2P_L)^R}{2}\Bigr)^{k},
\end{equation}
with $k$ the number of observables a shot is scored on: $k=24$ for BB Choi circuits, $k=2$ for the surface code, and $k=12$ or 1 for single-basis memory circuits. Here $\bigl(1+(1-2P_L)^R\bigr)/2$ is the probability that an observable flipping independently with probability $P_L$ per round has flipped an even number of times after $R$ rounds, so $P_L$ is an effective per-observable rate that assumes the $k$ observables fail independently at the same rate. For small rates $P_L\approx P_{\mathrm{shot}}/(kR)$.

\paragraph{Baselines and selection rules.} The baselines are Relay-BP-1 $\BPone=(1,1,1)$ and Relay-BP-5 $\BPfive=(5,1,1)$, lane 1 of the same traces. With $\mathcal C$ the fixed-depth configurations, we report
\begin{align}
c_{\mathrm{err}}&=\arg\min_{c\in\mathcal C:\,L(c)\le L(\BPone)}e(c),\\
c_{\mathrm{lat}}&=\arg\min_{c\in\mathcal C:\,e(c)\le e(\BPfive)}L(c),
\end{align}
and $c_{\mathrm{best}}=\arg\min_c e(c)$ without a budget. A setting meets \emph{both budgets} if $e(c)\le e(\BPfive)$ and $L(c)\le L(\BPone)$. Ties are broken by latency (or failures), then $K$, $M$, $Q$. For the hardware models the same rules use ASAP7 mean time or A100 mean time in place of $L$.

\paragraph{External references.} We estimate Cascade and Gu et al.'s other decoder error rates from their Figs.~2--3~\cite{Cascade2026}. Gu et al. report memory-experiment rates per logical qubit per round; their BP graph choice is not specified. In \cref{tab:sota}, ratios use the Relay-BP baseline in each source; leg caps, memory experiments, sampling and depth definitions vary. Only within-study comparisons explicitly run on common samples are paired. Our GPU comparison times a re-implemented Cascade network at batch one on an A100, separately from the published accuracy estimates and inference timings.

\section{Algorithmic results}\label{sec:alg}

\subsection{Best achievable accuracy}\label{sec:best}

\begin{figure}[!t]
\centering
\includegraphics[width=\linewidth]{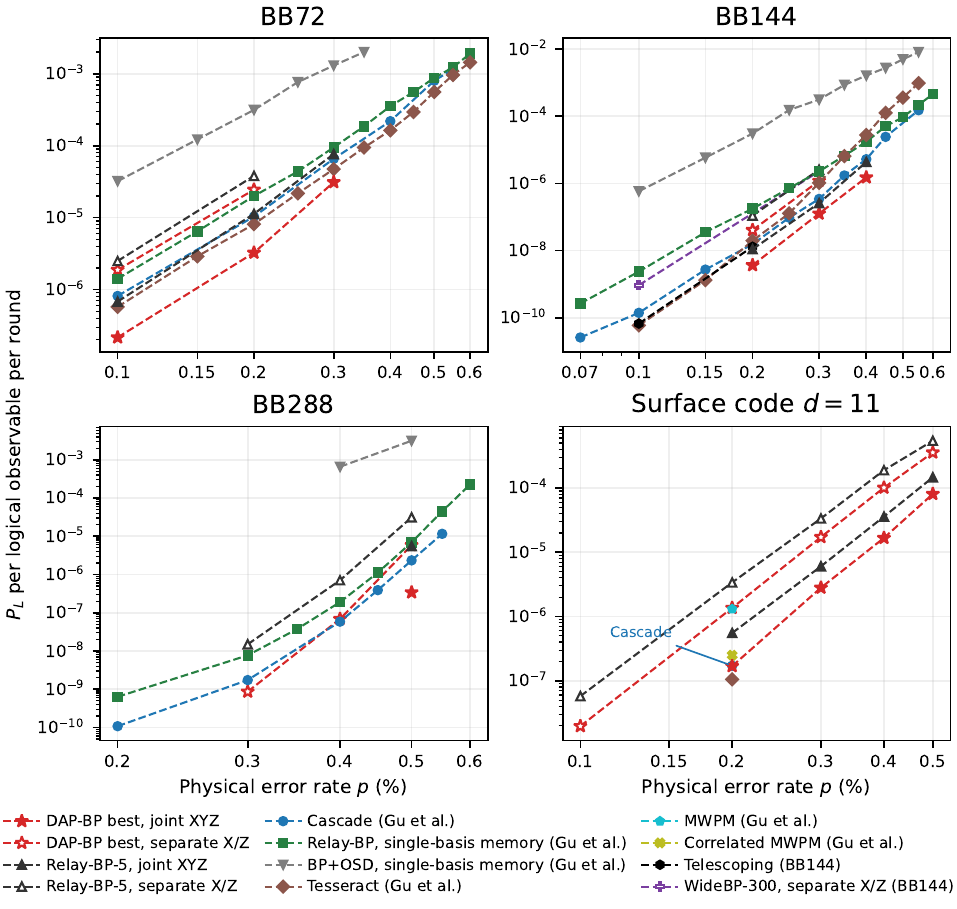}
\caption{Lowest observed error rate per logical observable per round against physical error rate, regardless of complexity. Hollow markers: separate X/Z decoding; filled markers: joint XYZ decoding. Each \DAPBP{} point is the lowest rate among fixed-depth and available same-shot minimum-weight advanced settings; Relay-BP-5~\cite{Relay2025} is run on the same shots. Cascade, Relay-BP, BP+OSD, short-beam Tesseract and, for the surface code at $p=0.2\%$ and $d=11$, MWPM and correlated MWPM are estimates read from Gu et al.'s plots~\cite{Cascade2026}. We use the telescoping rates as published~\cite{Telescoping2026} and approximate WideBP-300's per-observable rate by dividing its combined X/Z block rate per round by 24~\cite{WideBP2026}. The single published surface Cascade point at $p=0.2\%$ nearly coincides with our joint \DAPBP{} marker and is called out for visibility; no other surface Cascade noise rate is reported. Data and fixed/advanced values: \cref{tab:best}.}
\label{fig:best}
\end{figure}

\Cref{fig:best} compares the lowest measured fixed- or minimum-weight advanced \DAPBP{} error rate for each code, $p$ and decoding mode with same-shot Relay-BP-5 and published decoders~\cite{Cascade2026}. The complete values are in \cref{tab:best} of \cref{app:best}.

\paragraph{\DAPBP{} reaches lower BB error rates than the plotted Cascade points.} For example, at BB144 with joint XYZ decoding at $p=0.3\%$, the most accurate minimum-weight \DAPBP{} setting has $P_L=1.26\times10^{-7}$, about 63\% below the $3.45\times10^{-7}$ estimate read from the published Cascade plot. These are point estimates, not a test of statistical significance. \Cref{fig:best} shows other published points, including Tesseract, WideBP-300~\cite{WideBP2026} and the telescoping decoder~\cite{Telescoping2026}; \cref{tab:best} gives the underlying DAP-BP and Cascade values. On surface $d=11$ at $p=0.2\%$, our joint result is close to Cascade's plotted point, while Tesseract has a lower plotted rate.

\paragraph{Against Relay-BP-5, the most accurate configurations lower LER.} On BB144 with joint XYZ decoding at $p=0.3\%$, the best fixed-depth setting has LER per round $3.03\times10^{-6}$, 0.49 times Relay-BP-5's $6.21\times10^{-6}$. \Cref{tab:best} gives the other lowest-LER settings; \cref{fig:alg-tradeoff} shows the LER--iteration tradeoffs.

\paragraph{Advanced configurations can lower the observed minimum further.} At BB72 with joint XYZ decoding at $p=0.2\%$, the minimum-weight advanced frontier reaches LER per round $7.80\times10^{-5}$ versus $1.05\times10^{-4}$ for the best fixed-depth setting (26\% lower). \Cref{tab:best} gives the other code/$p$ minima.

\subsection{LER against critical-path iterations}\label{sec:alg-front}

\begin{figure}[!t]
\centering
\includegraphics[width=\linewidth]{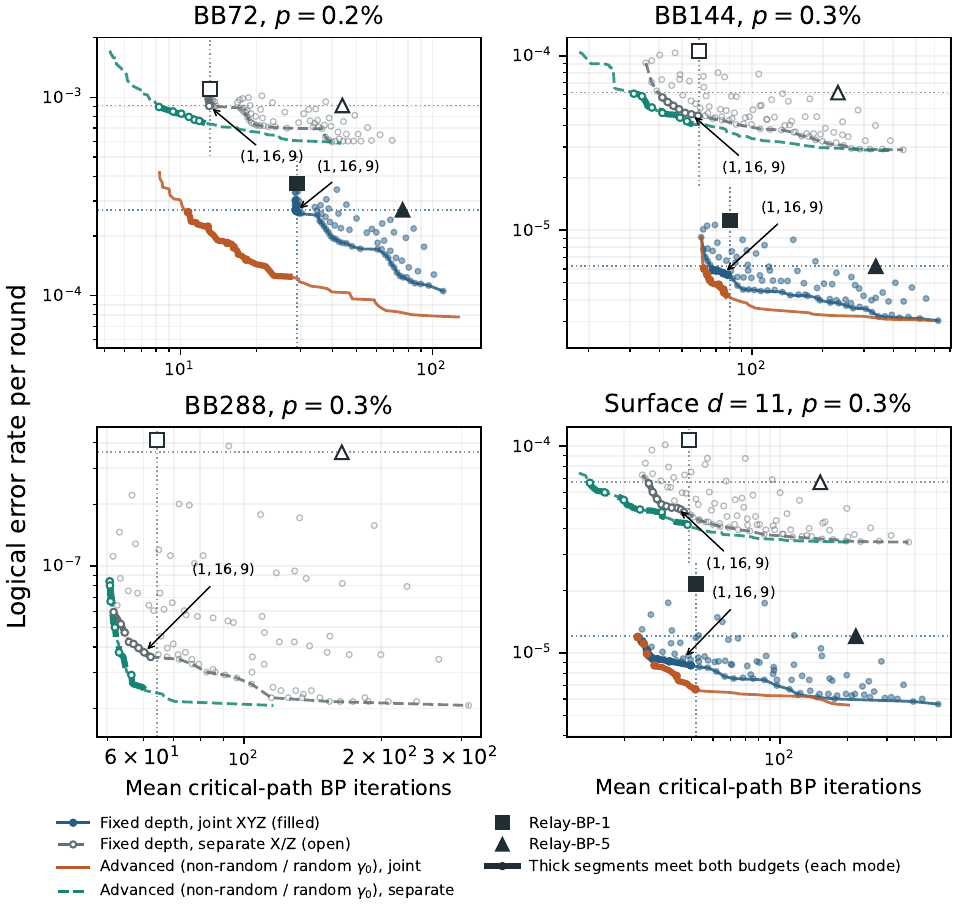}
\caption{LER per round versus mean critical-path BP iterations. Small points: fixed-depth $(M,K,Q)$ configurations for each available mode (filled: joint XYZ decoding; open: separate X/Z decoding). Black arrows identify fixed $(1,16,9)$, which meets both mode-specific budgets in all seven shown populations. Lines join nondominated fixed-depth and advanced settings (adaptive depth, with some random-$\gamma_0$ lanes where available) to form Pareto frontiers. Thick connected segments with markers meet both the Relay-BP-1 iteration and Relay-BP-5 LER budgets for their own mode. Other noise rates are in \cref{app:fronts}.}
\label{fig:alg-tradeoff}
\end{figure}

\Cref{fig:alg-tradeoff} gives representative LER-versus-iteration results for each code, comparing fixed-depth and available adaptive-depth frontiers with Relay-BP-1 and Relay-BP-5 on matched samples. The highlighted frontier segments reach Relay-BP-5's LER within Relay-BP-1's mean iteration budget. Results for every studied code, physical error rate and decoding mode appear in \cref{app:fronts}; the selected fixed-depth settings are listed in \cref{tab:alg-sep,tab:alg-joint}.

\paragraph{\DAPBP{} trades BP iterations for accuracy.} At BB144 with joint XYZ decoding at $p=0.3\%$, fixed $(1,16,10)$ lowers Relay-BP-1's LER per round from $1.14\times10^{-5}$ to $5.55\times10^{-6}$ (51\%) within its mean iteration budget; fixed $(1,16,6)$ reaches Relay-BP-5's LER with 80\% fewer mean critical-path iterations. These are different settings selected from the fixed grid. \Cref{tab:alg-sep,tab:alg-joint} report the other populations; BB72's fixed-depth gain is limited by duplicate first-leg candidates (\cref{sec:adv-results}).

\begin{figure}[!t]
\centering
\includegraphics[width=\linewidth]{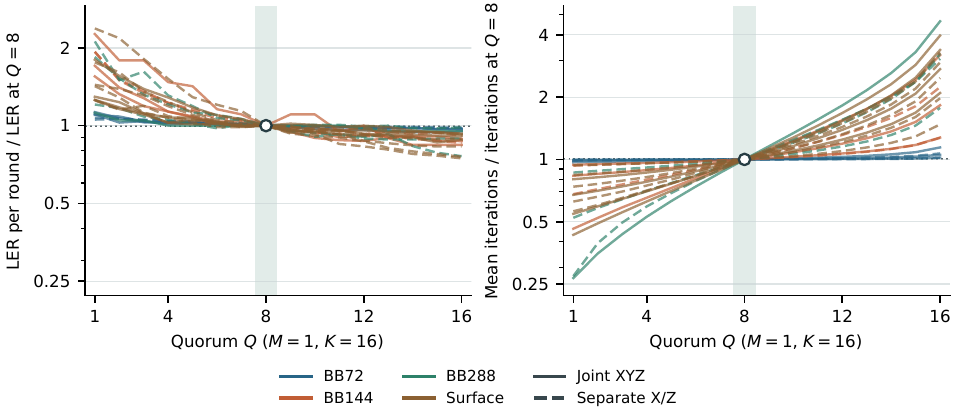}
\caption{Effect of quorum $Q$ on all 23{} studied code/rate/mode populations, holding $M=1$ and $K=16$ fixed within each same-shot population. Left: LER per round divided by that population's LER at $Q=8$; right: mean critical-path BP iterations divided by its mean at $Q=8$. Thus every curve passes through 1.0 at the shaded $Q=8$ reference; smaller values mean lower LER or fewer iterations, respectively. Colours distinguish codes; solid and dashed lines distinguish joint XYZ and separate X/Z decoding. The baseline-budget sweep and absolute rates are in \cref{fig:qsweep,tab:qsw}.}
\label{fig:quorum-compact}
\end{figure}

\paragraph{An intermediate quorum balances both costs.} Fixed $(1,16,9)$ meets both budgets in all seven populations shown in \cref{fig:alg-tradeoff} and 21 of 23{} overall (\cref{tab:region}). A common advanced setting also meets both budgets in the seven shown populations: start at $M=1$, continue to $M_2=2$ if the $Q$-th first-candidate arrival takes at least $\theta=136$ BP iterations, and use $K=16$, $Q=6$ and minimum-weight selection. BB72 uses 8 non-random-$\gamma_0$ plus 8 random-$\gamma_0$ lanes; the other codes use 16 non-random-$\gamma_0$ lanes. In \cref{fig:quorum-compact}, first-success $Q=1$ uses fewer iterations than $Q=8$ but has higher LER in every population; waiting for all 16 lanes often costs much more. At BB144 with joint XYZ decoding at $p=0.3\%$, $Q=8$ lowers LER by 35\% versus $Q=1$ for 20\% more mean iterations; $Q=16$ lowers LER a further 13\% but increases iterations by 83\% relative to $Q=8$. The $Q=8$ setting meets both Relay-BP budgets in 20 of 23{} populations (\cref{tab:region}); unlike this figure's $Q=8$ reference, those budgets vary by population.

\paragraph{Depth adaptation further improves the tradeoff.} At the lowest LERs, fixed depth must pay $M=5$ on every syndrome. On BB144 with joint XYZ decoding at $p=0.3\%$, the fastest fixed setting at LER per round $3.55\times10^{-6}$, $(5,16,8)$, is matched by an adaptive-depth setting ($K=16$, $Q=10$, $M_2=5$, $\theta=186$ BP iterations, non-random $\gamma_0$) with 64\% fewer mean critical-path iterations, and AD20 at $Q=8$ needs 46\% fewer than the fastest fixed setting at its LER. On BB72 with joint XYZ decoding at $p=0.2\%$, the mixed-lane configuration C2 (\cref{sec:advanced}) lowers the best fixed setting's budgeted LER per round from $2.68\times10^{-4}$ to $1.42\times10^{-4}$ (47\%). Other populations are in \cref{app:analysis}.

\subsection{LER against 99th-percentile iterations}\label{sec:alg-p99}

\begin{figure}[!t]
\centering
\includegraphics[width=\linewidth]{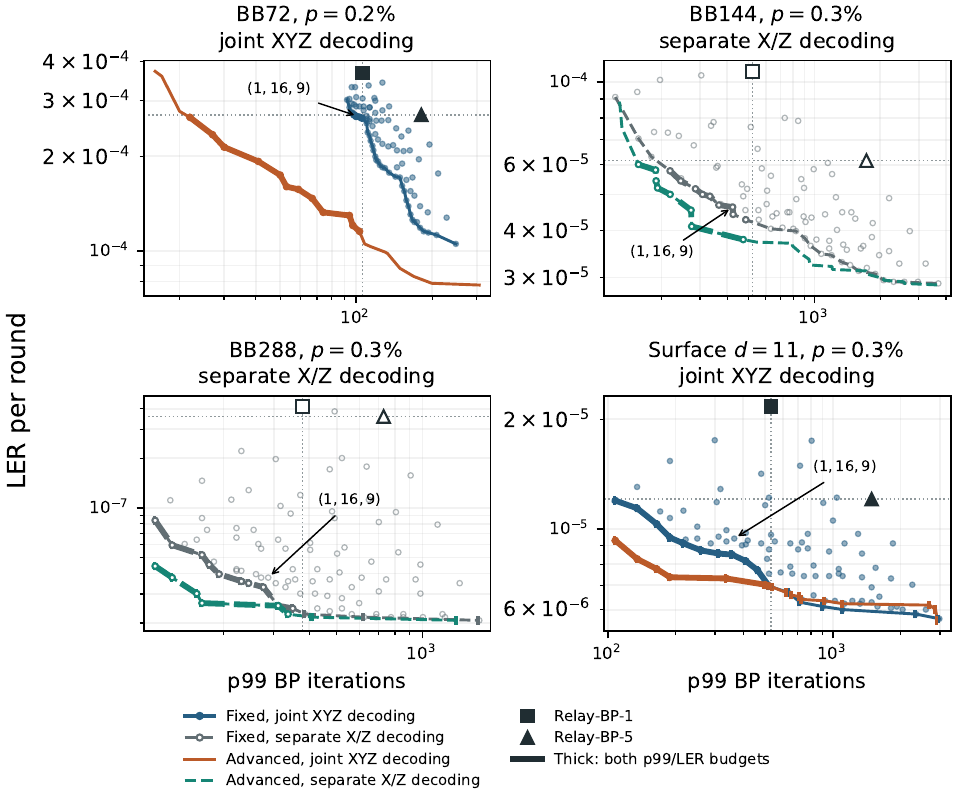}
\caption{LER per round versus 99th-percentile critical-path BP iterations:
BB72 with joint XYZ decoding at $p=0.2\%$, BB144 with separate X/Z decoding at $p=0.3\%$, BB288 with separate X/Z decoding
at $p=0.3\%$ and surface code $d=11$ with joint XYZ decoding at $p=0.3\%$. Small points show
fixed-depth settings; black arrows identify fixed $(1,16,9)$, which meets
both the p99 iteration and LER budgets in all four panels. Lines join nondominated fixed-depth
and minimum-weight advanced settings. Thick segments meet both budgets;
dotted guides mark the Relay-BP-1 p99 and Relay-BP-5 LER budgets.
Horizontal bars mark histogram-derived p99 intervals; the corresponding
points use their upper bounds. BB288 and surface use non-random-$\gamma_0$
adaptive depth, while BB72 and BB144 include random-$\gamma_0$ lanes.
Each p99 replay matches its LER archive.}
\label{fig:alg-p99}
\end{figure}

Mean iterations can hide a long critical-path tail. \Cref{fig:alg-p99}
compares the LER--tail-iteration Pareto frontiers on four matched archives.
The horizontal coordinate is the 99th percentile of the per-decode
critical-path BP iterations.

\paragraph{Advanced settings improve the tail--accuracy tradeoff.}
The common $M_2=2$ setting from \cref{sec:alg-front} also meets both
budgets in all four panels.
On BB72 with joint XYZ decoding at $p=0.2\%$, an advanced Pareto point reaches the
fixed-depth minimum LER per round of $1.05\times10^{-4}$ with 56\% fewer
99th-percentile critical-path iterations than fixed depth.
At BB288 with separate X/Z decoding at $p=0.3\%$, non-random-$\gamma_0$ adaptive depth reaches the
fixed minimum LER per round of $2.07\times10^{-8}$ with about 16\% fewer
99th-percentile iterations than fixed depth.

\section{Hardware results}\label{sec:hw}

\subsection{ASAP7 ASIC model}\label{sec:asap7}

\begin{figure}[!t]
\centering
\includegraphics[width=\linewidth]{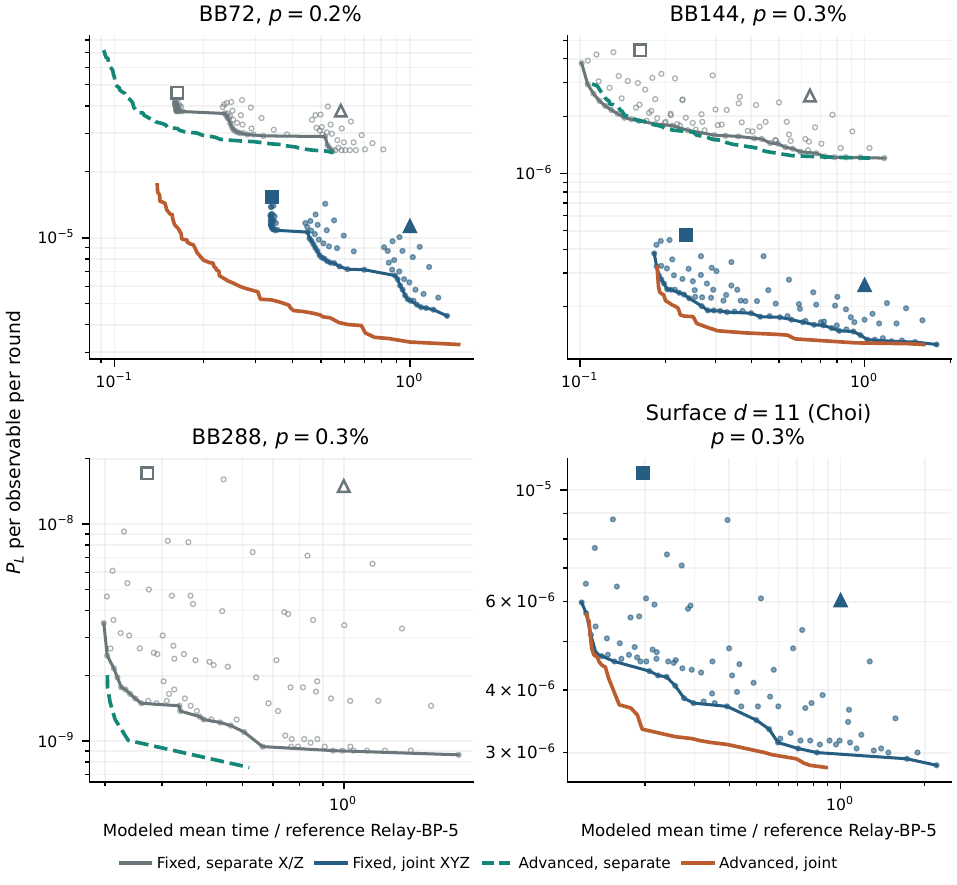}
\caption{Representative ASAP7 modelled mean-time versus $P_L$ (logical error probability per observable per round): BB72 at $p=0.2\%$, BB144 and BB288 at $p=0.3\%$, and surface code $d=11$ with joint XYZ decoding on Choi circuits at $p=0.3\%$, matching the surface rate in \cref{fig:alg-tradeoff,fig:alg-p99}. The surface panel shows joint XYZ decoding on Choi circuits only; other surface modes and rates appear in \cref{app:hw-fronts}. All plotted mean latencies are normalized by the joint Relay-BP-5 mean latency when available, or by the separate Relay-BP-5 mean latency otherwise; the chosen Relay-BP-5 reference is therefore at 1.0 in each panel. At 1.0, the modelled mean times are BB72 1.25~$\mu$s, BB144 4.49~$\mu$s, BB288 2.14~$\mu$s and surface 2.36~$\mu$s (BB288 uses separate Relay-BP-5; the others use joint); multiply a plotted x-coordinate by its panel's reference to obtain $\mu$s. Grey/open and blue/filled: separate X/Z and joint XYZ fixed-depth decoding settings and their Pareto frontiers. Teal dashed and orange solid: matched-sample cycle-order adaptive-depth Pareto frontiers (random-$\gamma_0$ lanes for both BB72 modes). Curves connect scored nondominated settings, not interpolated measurements.}
\label{fig:hw-representative}
\end{figure}

\Cref{fig:hw-representative} shows four representative $P_L$-versus-mean-time panels, with all timed rates in \cref{app:hw-fronts}.

Each panel normalizes its plotted decoding modes to joint Relay-BP-5 when available, otherwise separate Relay-BP-5; \cref{tab:asap7} gives the modelled absolute mean and p99 reference times. The fixed-depth and advanced Pareto frontiers connect nondominated scored settings on matched samples, exposing lower LER at a given time or lower time at a given LER. Advanced points are reselected in ASAP7 cycle order, including BP, candidate-scoring, relay-boundary and arbitration cycles. Both BB72 modes use random-$\gamma_0$ lanes with adaptive depth; BB144, BB288 and surface-code advanced curves use non-random $\gamma_0$. Fixed and advanced points in each panel come from the same samples. Times are modelled from RTL-schedule cycle counts at ASAP7 scenario clocks.

\paragraph{The Pareto fronts preserve the gains in the modelled cycle schedule.} At BB144 with joint XYZ decoding at $p=0.3\%$, fixed $(1,16,10)$ lowers Relay-BP-1's LER by 51\% within its modelled mean decode time; fixed $(1,16,6)$ reaches Relay-BP-5's LER in 0.911~$\mu$s rather than 4.494~$\mu$s modelled mean time (80\% less). The relay-boundary, scoring and arbitration cycles therefore preserve this example's iteration-model gain. For the surface code with joint XYZ decoding on Choi circuits at $p=0.3\%$, an adaptive frontier point reaches the same LER per round as fixed $(5,16,16)$ ($5.67\times10^{-6}$) at 1.831~$\mu$s rather than 5.198~$\mu$s modelled mean time (65\% less).

\paragraph{The tail shrinks more than the mean.} On BB144 with joint XYZ decoding at $p=0.4\%$, fixed $(1,16,2)$ has LER per round $9.09\times10^{-5}$ rather than Relay-BP-5's $1.04\times10^{-4}$, yet its modelled 99th-percentile time is 4.64~$\mu$s rather than 112~$\mu$s (96\% lower). Cancellation at the $Q$-th arrival avoids waiting for slow lanes; the corresponding baselines for other code/$p$ pairs are in \cref{tab:asap7-all}.

\begin{table}[!tb]
\centering\small
\setlength{\tabcolsep}{4pt}
\caption{ASAP7 modelled-time selections for the code/rate/modes in \cref{fig:hw-representative}. Ref.\ gives the joint Relay-BP-5 absolute mean / p99 time where timed, otherwise separate Relay-BP-5. Red.\ is LER reduction within the same-mode Relay-BP-1 mean-time budget; mean Saved is time saving at no higher LER than same-mode Relay-BP-5, and p99 Saved compares that selected setting's p99 time with Relay-BP-5. The selections can differ. $\ddagger$: latency replay covers a subset of the LER sample. All settings and rates are in \cref{tab:asap7-all}.}
\label{tab:asap7}
\resizebox{\linewidth}{!}{%
\begin{tabular}{lrlrrrr}
\toprule
Code & $p$ (\%) & Dec. & Ref.\ mean / p99 ($\mu$s) & Red.\ (\%) & Mean saved (\%) & p99 saved (\%)\\
\midrule
BB72 & 0.2 & sep & 1.25 / 2.54 & 17.8 & 72.2 & 44.0 \\
BB72 & 0.2 & joint & 1.25 / 2.54 & 27.3 & 66.0 & 49.5 \\
BB144 & 0.3 & sep & 4.49 / 15.0 & 57.5 & 81.8 & 87.2 \\
BB144 & 0.3 & joint & 4.49 / 15.0 & 51.2 & 79.7 & 81.6 \\
BB288$^\ddagger$ & 0.3 & sep & 2.14 / 8.43 & 91.3 & 70.2 & 83.9 \\
Surface & 0.3 & joint & 2.36 / 14.7 & 57.9 & 88.1 & 92.5 \\
 
\bottomrule
\end{tabular}}
\end{table}

\subsection{A100 GPU}\label{sec:gpu}

\begin{figure}[!t]
\centering
\includegraphics[width=\linewidth]{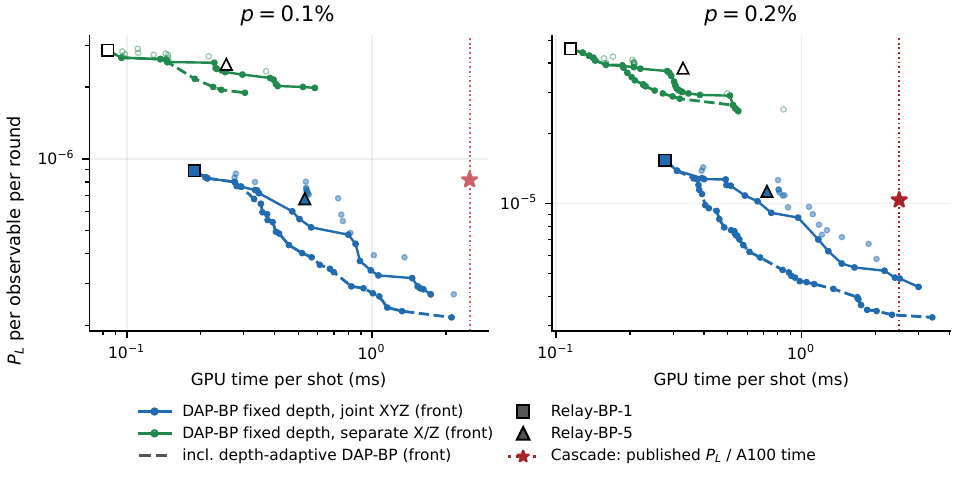}
\caption{BB72 on the A100: $P_L$ against measured batch-1 GPU time per shot at $p=0.1$ and $0.2\%$. Points: timed fixed-depth settings (filled: joint XYZ; open: separate X/Z); solid connected lines: fixed frontiers; dashed connected lines: frontiers including additional A100-timed minimum-weight mixed-lane configurations. Connected vertices are scored settings, not interpolated measurements. Squares / triangles: Relay-BP-1 / Relay-BP-5. Red star: Cascade's published $P_L$ at our re-implementation's measured A100 batch-1 latency; dotted line marks that latency.}
\label{fig:gpu-bb72}
\end{figure}

\Cref{fig:gpu-bb72} compares BB72 at $p=0.1$ and $0.2\%$ on an A100: \DAPBP{} single-shot latency is measured on the study circuits, and the re-implemented Cascade network is measured at batch one on the same GPU. The full A100 selection table and the BB144, BB288 and surface-code figures are in \cref{app:gpu}.

\paragraph{Longer BP chains benefit most on the A100.} On BB288 with separate X/Z decoding at $p=0.5\%$, where single trajectories often need many relay legs, fixed $(1,16,1)$ lowers Relay-BP-1's LER by 75\% within its measured GPU time, and fixed $(1,4,1)$ reaches Relay-BP-5's LER 59\% faster (\cref{tab:gpu}).

\paragraph{BB72 on the A100.} At $p=0.2\%$ with joint XYZ decoding, the lowest timed $P_L$ comes from a minimum-weight mixed-lane setting and is 26\% below the lowest timed fixed-depth $P_L$, at about 12 times Relay-BP-1's GPU time. The A100 shares its compute resources among the $K$ lanes, unlike the per-lane engines of the ASAP7 model; \cref{app:gpu-platform} details how this affects the other codes.

\FloatBarrier

\section{Discussion}\label{sec:discussion}

\paragraph{Why an intermediate quorum works.} Two order statistics compete. Accuracy depends on how many valid candidates the minimum-weight selector sees, and the marginal value of one more candidate falls quickly once a handful are available. Latency depends on the $Q$-th successful completion time, and completion times have a heavy right tail, so the last few lanes cost far more time than the first. An intermediate $Q$ stops just before the tail. The same reasoning explains why $(1,16,Q)$ beats $(5,1,1)$: five sequential convergences in one chain are replaced by several parallel first convergences, so search breadth replaces search depth, and cancellation removes the slow chains that set Relay-BP-5's tail.

\paragraph{Where the gains come from.} At $M=1$, all non-random-$\gamma_0$ lanes of fixed-depth \DAPBP{} share the first leg, so the gains there come from shots whose first leg fails, which are also the shots that dominate both failures and latency. This is why the gain grows with code size, why BB72 gains little from fixed-depth \DAPBP{}, and why random-$\gamma_0$ lanes recover the gain where the lane-agreement share is high. Adaptive depth acts on the other cost, the mean depth of accurate settings, and composes with random $\gamma_0$ where both kinds of shot occur.

\paragraph{Where \DAPBP{} stands.} Against its own baselines, in each of the 23{} studied populations, at least one setting achieves an LER no higher than Relay-BP-5 within Relay-BP-1's mean iterations. Fixed depth alone does so in 21{} populations; advanced settings add both BB72 modes at $p=0.1\%$ (\cref{fig:alg-bb72}). In the four populations with tail replays (\cref{fig:alg-p99}), fixed $(1,16,9)$ also meets the Relay-BP-1 99th-percentile iteration budget. With joint decoding it reaches error rates below those Cascade reports on the BB codes, and it does so with a decoder that needs no training, returns a syndrome-consistent correction, and is retuned at run time through $M$ and $Q$. Cascade has calibrated output probabilities and the better surface-code operating points. \DAPBP{}'s latency case rests on dedicated hardware, where each lane has its own engine.

\paragraph{Design guideline.} \Cref{tab:guideline} summarises the configuration the evidence supports.

\begin{table}[t]
\centering\small
\caption{Recommended \DAPBP{} configuration.}
\label{tab:guideline}
\begin{tabularx}{\linewidth}{@{}lX@{}}
\toprule
Knob & Recommendation\\
\midrule

Width $K$ & 16 (sets the number of BP engines)\\
Depth $M$ & Runtime control: start at 1; deepen hard syndromes (AD20), or use $M=2$ at high $p$ when fixed-depth decoding\\
Quorum $Q$ & Runtime control: 6--10 for the usual tradeoff; $Q=1$ when the latency budget binds\\
Short codes (lane agreement $\gtrsim$50\%) & 2--4 non-random-$\gamma_0$ + 12--14 random-$\gamma_0$ lanes, $Q=8$--11\\
Mean-occupancy budget & Adaptive depth AD20, validated per code on stored traces\\
Deadline & Size so the deadline-miss rate is well below the target LER (\cref{sec:deadline})\\
\bottomrule
\end{tabularx}
\end{table}

\section{Conclusion}\label{sec:conclusion}

Depth-adaptive parallel BP decoding separates per-trajectory depth $M$, parallel width $K$ and the quorum $Q$, and exposes a useful intermediate-quorum operating region. In each of the 23{} studied populations, at least one \DAPBP{} configuration achieves an LER no higher than Relay-BP-5 within Relay-BP-1's mean iteration budget: fixed-depth configurations do so in 21{} populations, and advanced configurations in the remaining two BB72 populations. For example, on BB144 with joint XYZ decoding at $p=0.3\%$, fixed $(1,16,10)$ lowers Relay-BP-1's LER by 51\% within its mean iteration budget, while another fixed setting reaches Relay-BP-5's LER in 80\% fewer mean iterations. At lower LER, adaptive depth matches the LER of the fastest fixed-depth setting, $(5,16,8)$, with 64\% fewer mean iterations; random-$\gamma_0$ lanes on BB72 with joint XYZ decoding at $p=0.2\%$ lower the best budgeted fixed setting's LER by 47\%. The Pareto frontiers show how these policies exchange latency for LER. In the modelled ASAP7 schedule, BB144 with joint XYZ decoding at $p=0.3\%$ has an 82\% lower 99th-percentile time than Relay-BP-5 at no higher LER. The best BB144 setting with joint XYZ decoding at $p=0.3\%$ also has a 63\% lower $P_L$ than Cascade's published point. With lane storage provisioned for the supported maximum depth, $M$ and $Q$ can be adjusted at runtime.

\appendix
\noindent\textbf{Appendix guide.}
\Cref{app:best} contains Figure 3's data, the fixed-depth
Relay-BP-1-budget comparison and the BB144 cross-study table
normalized to each source's Relay-BP-5; \cref{app:fronts}
gives the full iteration frontiers. \Cref{app:hw-fronts,app:gpu} collect the all-rate ASAP7 and
A100 results. \Cref{app:alg-tables,app:deadline} give the per-population
selections and the deadline analysis.
\Cref{app:qsweep,app:analysis} analyse the quorum and advanced mechanisms; \cref{app:data} summarizes the decoder limits, replay protocol and study populations.

\section{Accuracy-versus-error-rate data}\label{app:best}

\begin{table}[H]
\centering\small
\setlength{\tabcolsep}{3pt}
\caption{Data underlying \cref{fig:best}, per logical observable per round. Fixed depth and advanced columns give the lowest measured rate in each policy family; advanced pools available same-shot minimum-weight settings. ``--'' means no same-shot advanced score. Cascade is reported by Gu et al. Ratios use the lower \DAPBP{} rate where both fixed and advanced scores are available.}
\label{tab:best}
\resizebox{\linewidth}{!}{%
\begin{tabular}{lrlrcrrrrr}
\toprule
& & & & \multicolumn{2}{c}{Fixed depth} & Advanced & & \multicolumn{2}{c}{DAP-BP / reference}\\
\cmidrule(lr){5-6}\cmidrule(lr){9-10}
Code & $p$ (\%) & Dec. & Relay-BP-5 & setting & $P_L$ & $P_L$ & Cascade & Cascade & Relay-BP-5\\
\midrule
BB72 & 0.1 & sep & $2.5{\times}10^{-6}$ & (5,16,16) & $2.0{\times}10^{-6}$ & $1.9{\times}10^{-6}$ & $8.2{\times}10^{-7}$ & 2.30 & 0.75 \\
BB72 & 0.1 & joint & $6.8{\times}10^{-7}$ & (5,16,13) & $2.7{\times}10^{-7}$ & $2.2{\times}10^{-7}$ & $8.2{\times}10^{-7}$ & 0.26 & 0.32 \\
BB72 & 0.2 & sep & $3.8{\times}10^{-5}$ & (5,16,8) & $2.5{\times}10^{-5}$ & $2.4{\times}10^{-5}$ & $1.0{\times}10^{-5}$ & 2.36 & 0.64 \\
BB72 & 0.2 & joint & $1.1{\times}10^{-5}$ & (5,16,16) & $4.4{\times}10^{-6}$ & $3.3{\times}10^{-6}$ & $1.0{\times}10^{-5}$ & 0.31 & 0.29 \\
BB72 & 0.3 & joint & $7.6{\times}10^{-5}$ & (5,16,16) & $3.9{\times}10^{-5}$ & $3.1{\times}10^{-5}$ & $6.6{\times}10^{-5}$ & 0.47 & 0.41 \\
BB144 & 0.2 & sep & $1.1{\times}10^{-7}$ & (5,16,16) & $4.2{\times}10^{-8}$ & $4.1{\times}10^{-8}$ & $1.6{\times}10^{-8}$ & 2.63 & 0.37 \\
BB144 & 0.2 & joint & $1.1{\times}10^{-8}$ & (5,16,8) & $3.7{\times}10^{-9}$ & -- & $1.6{\times}10^{-8}$ & 0.24 & 0.33 \\
BB144 & 0.3 & sep & $2.6{\times}10^{-6}$ & (5,16,16) & $1.2{\times}10^{-6}$ & $1.2{\times}10^{-6}$ & $3.5{\times}10^{-7}$ & 3.45 & 0.46 \\
BB144 & 0.3 & joint & $2.6{\times}10^{-7}$ & (5,16,16) & $1.3{\times}10^{-7}$ & $1.3{\times}10^{-7}$ & $3.5{\times}10^{-7}$ & 0.37 & 0.49 \\
BB144 & 0.4 & joint & $4.4{\times}10^{-6}$ & (5,16,14) & $1.5{\times}10^{-6}$ & $1.5{\times}10^{-6}$ & $5.3{\times}10^{-6}$ & 0.29 & 0.35 \\
BB288 & 0.3 & sep & $1.5{\times}10^{-8}$ & (5,16,16) & $8.6{\times}10^{-10}$ & $8.6{\times}10^{-10}$ & $1.7{\times}10^{-9}$ & 0.50 & 0.06 \\
BB288 & 0.4 & sep & $7.1{\times}10^{-7}$ & (5,16,14) & $6.9{\times}10^{-8}$ & $7.0{\times}10^{-8}$ & $5.9{\times}10^{-8}$ & 1.17 & 0.10 \\
BB288 & 0.5 & sep & $3.1{\times}10^{-5}$ & (5,16,13) & $6.2{\times}10^{-6}$ & $5.9{\times}10^{-6}$ & $2.3{\times}10^{-6}$ & 2.50 & 0.19 \\
BB288 & 0.5 & joint & $5.6{\times}10^{-6}$ & (5,16,1) & $3.4{\times}10^{-7}$ & -- & $2.3{\times}10^{-6}$ & 0.15 & 0.06 \\
Surface & 0.1 & sep & $5.8{\times}10^{-8}$ & (5,16,4) & $2.0{\times}10^{-8}$ & $2.0{\times}10^{-8}$ & -- & -- & 0.34 \\
Surface & 0.2 & sep & $3.4{\times}10^{-6}$ & (5,16,13) & $1.4{\times}10^{-6}$ & $1.4{\times}10^{-6}$ & $1.7{\times}10^{-7}$ & 7.92 & 0.40 \\
Surface & 0.2 & joint & $5.5{\times}10^{-7}$ & (5,16,16) & $1.7{\times}10^{-7}$ & -- & $1.7{\times}10^{-7}$ & 0.98 & 0.31 \\
Surface & 0.3 & sep & $3.3{\times}10^{-5}$ & (5,16,16) & $1.7{\times}10^{-5}$ & $1.7{\times}10^{-5}$ & -- & -- & 0.51 \\

Surface & 0.3 & joint & $6.0{\times}10^{-6}$ & (5,16,16) & $2.8{\times}10^{-6}$ & $2.8{\times}10^{-6}$ & -- & -- & 0.46 \\
Surface$^\dagger$ & 0.4 & sep & $1.9{\times}10^{-4}$ & (5,16,10) & $1.1{\times}10^{-4}$ & $1.0{\times}10^{-4}$ & -- & -- & 0.53 \\
Surface & 0.4 & joint & $3.6{\times}10^{-5}$ & (5,16,10) & $2.0{\times}10^{-5}$ & $1.7{\times}10^{-5}$ & -- & -- & 0.47 \\
Surface$^\dagger$ & 0.5 & sep & $5.4{\times}10^{-4}$ & (5,16,10) & $3.8{\times}10^{-4}$ & $3.6{\times}10^{-4}$ & -- & -- & 0.66 \\
Surface & 0.5 & joint & $1.5{\times}10^{-4}$ & (5,16,16) & $8.5{\times}10^{-5}$ & $8.1{\times}10^{-5}$ & -- & -- & 0.55 \\
 
\bottomrule
\end{tabular}}
\end{table}

\subsection{External references at a within-study iteration budget}\label{app:cascade-table}\label{sec:field}
\Cref{fig:best} compares the lowest observed $P_L$ with published decoders.
Their iteration counts are not commensurate with ours: Cascade is a
neural network rather than a BP trajectory, other decoders have
different operations per step, and published latency measurements use
different hardware. We therefore make \emph{no cross-paper claim at a
matched complexity or time budget}. The iteration budget below is
defined only against our Relay-BP baselines on matched samples.
Gu et al. report memory-experiment rates per logical qubit per round;
their BP graph choice is not specified. The BB144 WideBP-300 points
combine separate X- and Z-memory block rates.

\paragraph{Fixed-depth accuracy within our Relay-BP-1 iteration budget.}
\Cref{tab:cascade} gives the fixed-depth setting with the lowest LER
within \emph{our} Relay-BP-1's mean iterations ($c_{\mathrm{err}}$);
\cref{fig:best} instead includes available adaptive settings without
that budget. At BB144 with joint XYZ decoding at $p=0.3\%$, $c_{\mathrm{err}}$ has
$P_L=2.31\times10^{-7}$, about 33\% below Cascade's plotted estimate
of $3.45\times10^{-7}$ per logical observable per round~\cite{Cascade2026}.
The estimate is from the authors' own memory circuit at the same code and physical
error rate; this difference is not a test of statistical significance. On our matched samples, it has LER per
round $5.55\times10^{-6}$ against Relay-BP-1's $1.14\times10^{-5}$
at no greater mean iterations (51\% lower).

\begin{table}[H]
\centering\small
\setlength{\tabcolsep}{2.5pt}
\caption{Accuracy at the same code and physical error rate, not matched computational cost: $P_L$ per logical observable per syndrome round. Cascade, Relay, BP+OSD and short-beam Tesseract are estimates read from Gu et al.'s plots~\cite{Cascade2026} (surface code: minimum-weight matching in the Relay column, correlated matching in the BP+OSD column). The remaining columns use our shots and \emph{fixed-depth} \DAPBP{} settings; $c_{\mathrm{err}}$ meets \emph{our} Relay-BP-1's mean-iteration budget. Unlike \cref{fig:best}, $c_{\mathrm{best}}$ excludes adaptive-depth policies. The last column divides this fixed-depth rate by the plotted Cascade $P_L$ from Gu et al.'s memory circuits.}
\label{tab:cascade}
\resizebox{\linewidth}{!}{%
\begin{tabular}{lrlrrrrrrrrr}
\toprule
& & & \multicolumn{4}{c}{Gu et al.} & \multicolumn{2}{c}{Single trajectory} & \multicolumn{2}{c}{\DAPBP{}} &\\
\cmidrule(lr){4-7}\cmidrule(lr){8-9}\cmidrule(lr){10-11}
Code & $p$ (\%) & Dec. & Cascade & Relay & BP+OSD & Tesseract & Relay-BP-1 & Relay-BP-5 & $c_{\mathrm{err}}$ & $c_{\mathrm{best}}$ & $c_{\mathrm{best}}$/Cascade\\
\midrule
BB72 & 0.1 & sep & $8.2{\times}10^{-7}$ & $1.4{\times}10^{-6}$ & $3.2{\times}10^{-5}$ & $5.7{\times}10^{-7}$ & $2.9{\times}10^{-6}$ & $2.5{\times}10^{-6}$ & $2.6{\times}10^{-6}$ & $2.0{\times}10^{-6}$ & 2.43 \\
BB72 & 0.1 & joint & $8.2{\times}10^{-7}$ & $1.4{\times}10^{-6}$ & $3.2{\times}10^{-5}$ & $5.7{\times}10^{-7}$ & $8.9{\times}10^{-7}$ & $6.8{\times}10^{-7}$ & $7.3{\times}10^{-7}$ & $2.7{\times}10^{-7}$ & 0.33 \\
BB72 & 0.2 & sep & $1.0{\times}10^{-5}$ & $2.0{\times}10^{-5}$ & $3.1{\times}10^{-4}$ & $8.1{\times}10^{-6}$ & $4.6{\times}10^{-5}$ & $3.8{\times}10^{-5}$ & $3.8{\times}10^{-5}$ & $2.5{\times}10^{-5}$ & 2.40 \\
BB72 & 0.2 & joint & $1.0{\times}10^{-5}$ & $2.0{\times}10^{-5}$ & $3.1{\times}10^{-4}$ & $8.1{\times}10^{-6}$ & $1.5{\times}10^{-5}$ & $1.1{\times}10^{-5}$ & $1.1{\times}10^{-5}$ & $4.4{\times}10^{-6}$ & 0.42 \\
BB72 & 0.3 & joint & $6.6{\times}10^{-5}$ & $9.5{\times}10^{-5}$ & $1.3{\times}10^{-3}$ & $4.7{\times}10^{-5}$ & $1.0{\times}10^{-4}$ & $7.6{\times}10^{-5}$ & $6.8{\times}10^{-5}$ & $3.9{\times}10^{-5}$ & 0.59 \\
BB144 & 0.2 & sep & $1.6{\times}10^{-8}$ & $1.8{\times}10^{-7}$ & $3.1{\times}10^{-5}$ & $2.0{\times}10^{-8}$ & $2.0{\times}10^{-7}$ & $1.1{\times}10^{-7}$ & $7.5{\times}10^{-8}$ & $4.2{\times}10^{-8}$ & 2.71 \\
BB144 & 0.2 & joint & $1.6{\times}10^{-8}$ & $1.8{\times}10^{-7}$ & $3.1{\times}10^{-5}$ & $2.0{\times}10^{-8}$ & $2.1{\times}10^{-8}$ & $1.1{\times}10^{-8}$ & $6.3{\times}10^{-9}$ & $3.7{\times}10^{-9}$ & 0.24 \\
BB144 & 0.3 & sep & $3.5{\times}10^{-7}$ & $2.3{\times}10^{-6}$ & $3.2{\times}10^{-4}$ & $1.0{\times}10^{-6}$ & $4.4{\times}10^{-6}$ & $2.6{\times}10^{-6}$ & $1.9{\times}10^{-6}$ & $1.2{\times}10^{-6}$ & 3.49 \\
BB144 & 0.3 & joint & $3.5{\times}10^{-7}$ & $2.3{\times}10^{-6}$ & $3.2{\times}10^{-4}$ & $1.0{\times}10^{-6}$ & $4.7{\times}10^{-7}$ & $2.6{\times}10^{-7}$ & $2.3{\times}10^{-7}$ & $1.3{\times}10^{-7}$ & 0.37 \\
BB144 & 0.4 & joint & $5.3{\times}10^{-6}$ & $1.7{\times}10^{-5}$ & $1.6{\times}10^{-3}$ & $2.8{\times}10^{-5}$ & $6.3{\times}10^{-6}$ & $4.4{\times}10^{-6}$ & $2.2{\times}10^{-6}$ & $1.5{\times}10^{-6}$ & 0.29 \\
BB288 & 0.3 & sep & $1.7{\times}10^{-9}$ & $7.7{\times}10^{-9}$ & -- & -- & $1.7{\times}10^{-8}$ & $1.5{\times}10^{-8}$ & $1.5{\times}10^{-9}$ & $8.6{\times}10^{-10}$ & 0.50 \\
BB288 & 0.4 & sep & $5.9{\times}10^{-8}$ & $1.9{\times}10^{-7}$ & $6.6{\times}10^{-4}$ & -- & $7.8{\times}10^{-7}$ & $7.1{\times}10^{-7}$ & $8.5{\times}10^{-8}$ & $6.9{\times}10^{-8}$ & 1.17 \\
BB288 & 0.5 & sep & $2.3{\times}10^{-6}$ & $7.0{\times}10^{-6}$ & $3.2{\times}10^{-3}$ & -- & $3.2{\times}10^{-5}$ & $3.1{\times}10^{-5}$ & $6.3{\times}10^{-6}$ & $6.2{\times}10^{-6}$ & 2.65 \\
BB288 & 0.5 & joint & $2.3{\times}10^{-6}$ & $7.0{\times}10^{-6}$ & $3.2{\times}10^{-3}$ & -- & $5.6{\times}10^{-6}$ & $5.6{\times}10^{-6}$ & $3.4{\times}10^{-7}$ & $3.4{\times}10^{-7}$ & 0.15 \\
Surface & 0.2 & sep & $1.7{\times}10^{-7}$ & $1.3{\times}10^{-6}$ & $2.5{\times}10^{-7}$ & $1.1{\times}10^{-7}$ & $6.2{\times}10^{-6}$ & $3.4{\times}10^{-6}$ & $2.1{\times}10^{-6}$ & $1.4{\times}10^{-6}$ & 8.25 \\
Surface & 0.2 & joint & $1.7{\times}10^{-7}$ & $1.3{\times}10^{-6}$ & $2.5{\times}10^{-7}$ & $1.1{\times}10^{-7}$ & $1.1{\times}10^{-6}$ & $5.5{\times}10^{-7}$ & $2.8{\times}10^{-7}$ & $1.7{\times}10^{-7}$ & 0.98 \\
 
\bottomrule
\end{tabular}}
\end{table}

\subsection{BB144 comparisons with other BP decoders}\label{app:sota}
Unlike \cref{fig:best}, which plots absolute $P_L$, \cref{tab:sota}
reports LER ratios to the Relay-BP baseline used by each source. Leg caps,
memory experiments, sampling protocols and depth definitions differ. The
parallelism column gives available paths or trials, not the number executed
simultaneously. Only comparisons explicitly run on common samples are paired.
These ratios do not rank decoders at equal compute or latency.
{\renewcommand{\arraystretch}{0.8}%
\begin{table}[H]
\centering
\caption{Decoders for the $[[144,12,12]]$ code. Ratios use the Relay-BP baseline in each source. Leg caps, memory experiments, sampling and depth definitions vary. Parallelism denotes available paths or trials, not necessarily simultaneous execution. Only within-study comparisons explicitly run on common samples are paired.}
\label{tab:sota}
\small
\setlength{\tabcolsep}{2.5pt}
\begin{tabularx}{\linewidth}{@{}>{\raggedright\arraybackslash}Xlrrrrr@{}}
\toprule
Decoder & Source & $p$ (\%) & \shortstack{Baseline\\legs} & Parallelism & LER ratio & \shortstack{Source-defined\\relative depth} \\
\midrule
\multicolumn{7}{@{}l}{\emph{Separate X/Z Relay-BP-5 baseline}} \\
Relay-BP-1 (301 legs) & \cite{WideBP2026} & 0.1 & 601 & 1 & 2.29 & 0.18 \\
Beam search, width 64 & \cite{WideBP2026} & 0.1 & 601 & $\le$128 & 1.33 & 0.25 \\
BP-OSD-CS10 & \cite{WideBP2026} & 0.1 & 601 & -- & 6.1 & -- \\
BP-SF, 100 trials & \cite{WideBP2026} & 0.1 & 601 & 100 & 7.2 & 0.19 \\
WideBP-20, quorum $q=5$ & \cite{WideBP2026} & 0.1 & 601 & 20 & 3.32 & 0.089 \\
WideBP-75, $q=5$ & \cite{WideBP2026} & 0.1 & 601 & 75 & 1.03 & 0.060 \\
WideBP-300, $q=5$ & \cite{WideBP2026} & 0.1 & 601 & 300 & 0.58 & 0.046 \\
TEMPO-BP ensemble & \cite{TEMPO2026} & 0.2--0.6 & 301 & 15 & 0.61--1.00 & 0.10--0.31 \\
BSD + split Relay-BP-5 & \cite{BSD2026} & 0.2 & 601 & 1$^{b}$ & 0.093 & -- \\
\DAPBP{} \cfg{1}{8}{3}, \cfg{1}{8}{4} & this work & 0.2, 0.3 & 601 & 8 & 0.95, 0.97 & 0.23, 0.22 \\
\DAPBP{} \cfg{1}{16}{10} & this work & 0.2, 0.3 & 601 & 16 & 0.68, 0.74 & 0.24, 0.25 \\
\DAPBP{} \cfg{5}{16}{16} & this work & 0.2, 0.3 & 601 & 16 & 0.38, 0.47 & 1.78, 1.90 \\
\midrule
\multicolumn{7}{@{}l}{\emph{Joint XYZ Relay-BP baseline}} \\
GARI-NMS ensemble & \cite{GARI2026} & 0.1 & 301 & 24 & on par$^{c}$ & -- \\
WideBP-300 (XYZ) & \cite{WideBP2026} & 0.3 & 601 & 300 & comparable$^{c}$ & -- \\
BSD + split Relay-BP-5 & \cite{BSD2026} & 0.2 & 601 & 1$^{b}$ & 0.37 & -- \\
CoDecoder + Relay-BP & \cite{CoDecoder2026} & 0.4 & 301 & -- & 0.50$^{a}$ & -- \\
\DAPBP{} \cfg{1}{16}{2} & this work & 0.2, 0.4 & 601 & 16 & 1.03, 0.87 & 0.22, 0.11 \\
\DAPBP{} \cfg{1}{8}{4}, \cfg{2}{16}{4} & this work & 0.2, 0.4 & 601 & 8, 16 & 0.61, 0.51 & 0.23, 0.24 \\
\DAPBP{} most accurate & this work & 0.2--0.4 & 601 & 16 & 0.33--0.49 & 0.92--1.85 \\
\bottomrule
\end{tabularx}
\par\smallskip\raggedright\footnotesize Baseline leg caps include the initial stage. WideBP reports cost-normalised depth; its beam paths and BP-SF trials ran serially and their parallel depth was inferred. TEMPO compares the mean over-member maximum with Relay-BP-5's mean: a $3.22$--$10.26\times$ reduction on BB144 (Supplementary Tables 2 and 7; 1,205 iterations per member, Relay cap 18,080). \DAPBP{} uses mean critical-path iterations.
\\$^{a}$Relative to full-DEM Relay-BP in the source's configuration (initial stage plus up to 300 later legs and a five-solution target).
$^{b}$One split primary decoder with an opposite-sector BP witness on Z-memory. The two BSD rows differ only in their baseline.
$^{c}$Qualitative comparison, not a numerical ratio; the WideBP XYZ point is from Z-memory.
\end{table}

}

\section{LER--iteration frontiers at all noise rates}\label{app:fronts}

\begin{figure}[H]
\centering
\includegraphics[width=\linewidth]{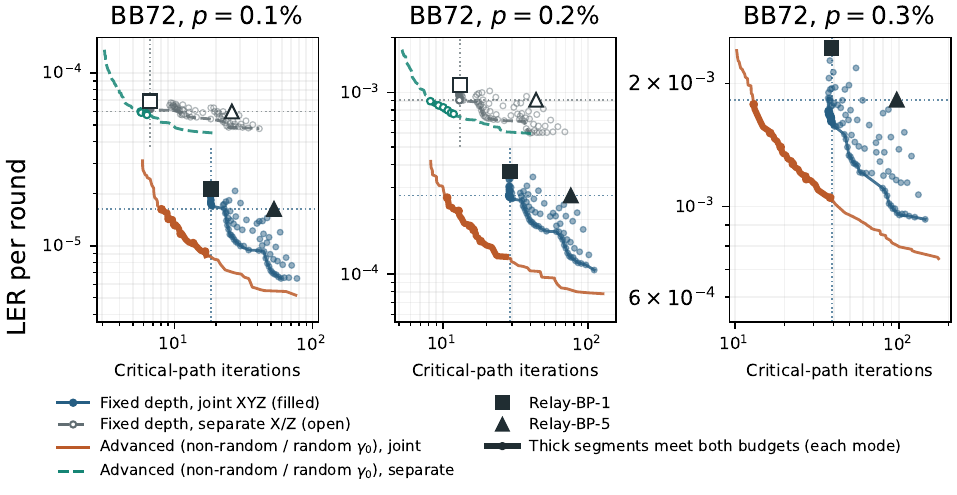}
\caption{BB72: LER per round against mean critical-path BP iterations, separate X/Z (open markers) and joint XYZ (filled), at $p=0.1$, $0.2$ and $0.3\%$ (joint only at $p=0.3\%$). Thin frontiers: fixed depth and adaptive depth with available random-$\gamma_0$ mixtures; thick segments meet both baseline budgets. Square: Relay-BP-1; triangle: Relay-BP-5; dotted guides: each mode's own budgets.}
\label{fig:alg-bb72}
\end{figure}

The figures in this section show fixed-depth points and both fixed and adaptive-depth
frontiers for each population with a same-shot advanced replay, including the
noise rates not selected for the main-text \cref{fig:alg-tradeoff}.
All displayed \DAPBP{} frontiers use minimum-weight selection. Selected fixed-depth
configurations are in \cref{tab:alg-sep,tab:alg-joint}.

\begin{figure}[!htbp]
\centering
\includegraphics[width=\linewidth]{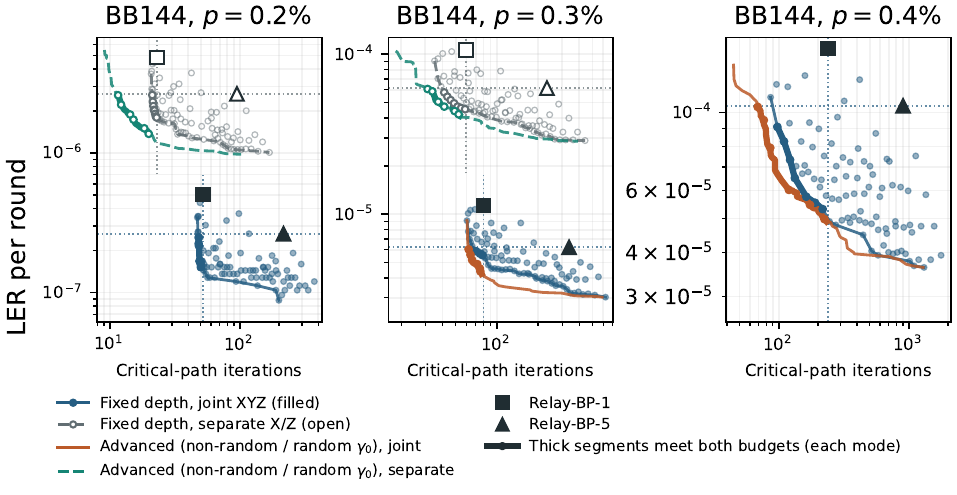}
\caption{BB144, same encoding, at $p=0.2$, $0.3$ and $0.4\%$. Joint $p=0.3\%$ uses adaptive-depth scores with non-random $\gamma_0$.}
\label{fig:alg-bb144}
\end{figure}

\begin{figure}[!htbp]
\centering
\includegraphics[width=\linewidth]{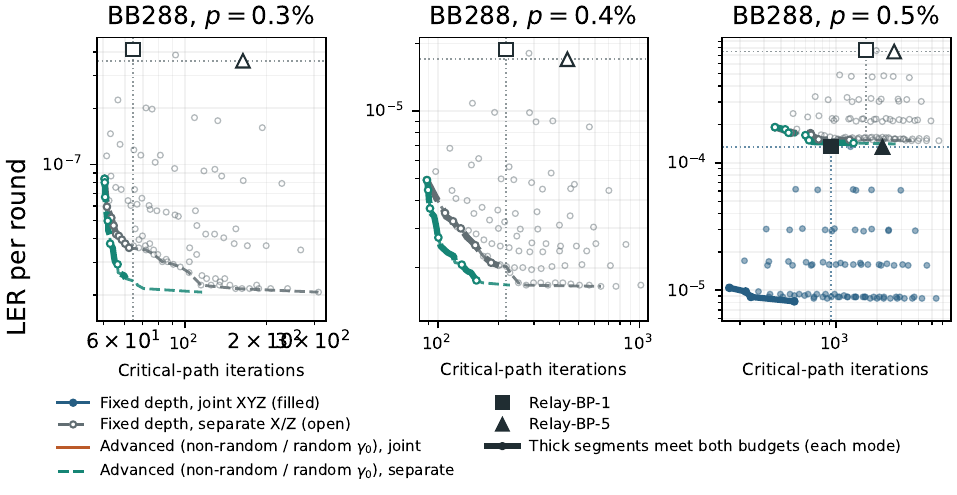}
\caption{BB288, same encoding, at $p=0.3$, $0.4$ and $0.5\%$ (joint decoding at $p=0.5\%$ only). Separate $p=0.3$ and $0.4\%$ use adaptive depth with non-random $\gamma_0$; }
\label{fig:alg-bb288}
\end{figure}

\begin{figure}[!htp]
\centering
\includegraphics[width=\linewidth]{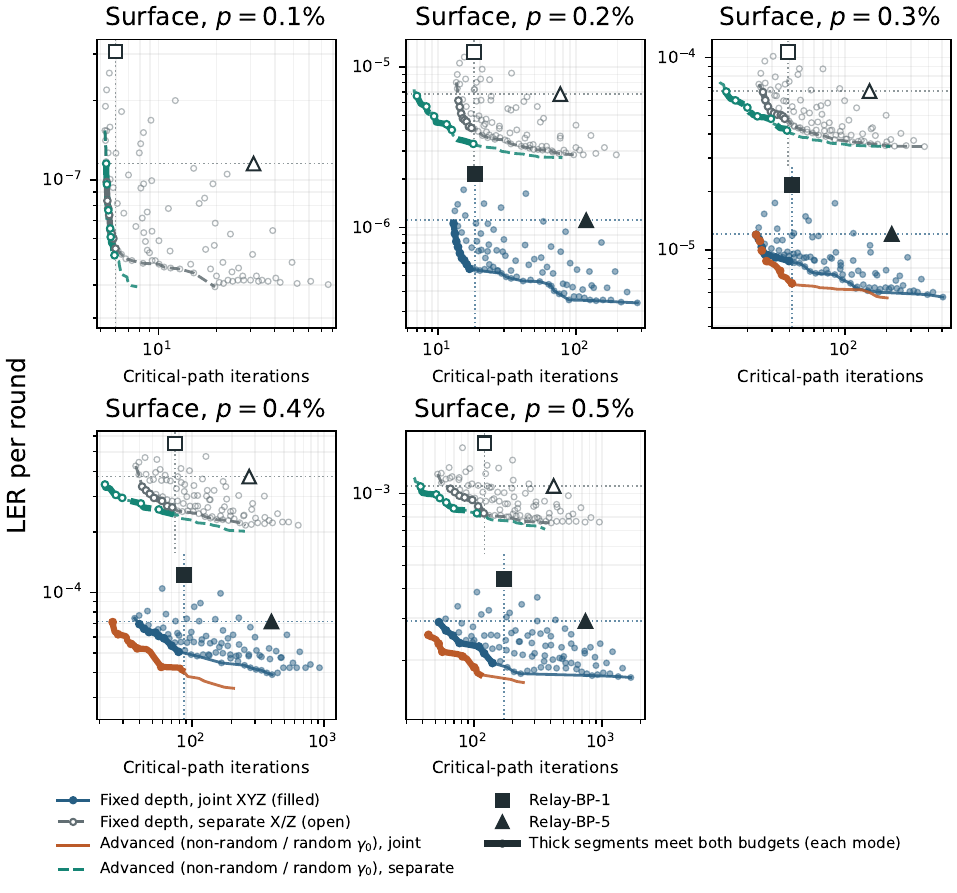}
\caption{Surface code $d=11$, same encoding. Separate points use independent memory-X/Z studies at $p=0.1$--$0.3\%$ and re-decoded Choi shots at $p=0.4$--$0.5\%$. Joint points cover $p=0.2$--$0.5\%$. Adaptive depth with non-random $\gamma_0$ supplies the separate $p=0.1\%$ and joint $p=0.3\%$ frontiers; the joint $p=0.2\%$ adaptive frontier, scored in ASIC cycle order, is in \cref{fig:hw-surface}.}
\label{fig:alg-surface}
\end{figure}
\FloatBarrier

\section{ASAP7 LER--latency frontiers at all noise rates}\label{app:hw-fronts}
These plots show the fixed-depth and available advanced configurations at
every scored physical error rate. Unlike the main-text \cref{fig:hw-representative},
their vertical axis is the shot LER per round, not $P_L$ per observable per round.
All times in a code/$p$ panel use the joint Relay-BP-5 reference when timed,
otherwise separate Relay-BP-5. Every plotted advanced frontier uses a
same-snapshot per-shot cycle-order replay.
\begin{table}[H]
\centering\small
\setlength{\tabcolsep}{2.5pt}
\caption{Full selections in the modelled ASAP7 cycle schedule. For each code and $p$, all mean / p99 time ratios use the \emph{same joint Relay-BP-5 reference} (1.00 / 1.00) if timed, otherwise separate Relay-BP-5. The Ref.\ column gives its absolute mean / p99 $\mu$s per shot, repeated for both modes so every plotted point can be converted back to modelled time. Red.\ is failure reduction versus same-mode Relay-BP-1; Saved and p99 Saved are percent savings versus \emph{same-mode} Relay-BP-5, preserving the within-mode selection rule. $\ddagger$: latency replay covers a subset of the LER sample.}
\label{tab:asap7-all}
\resizebox{\linewidth}{!}{%
\begin{tabular}{lrlrrrcrrcrrr}
\toprule
& & & \multicolumn{3}{c}{Baselines (mean / p99)} & \multicolumn{3}{c}{$c_{\mathrm{err}}$ (within $T(\BPone)$)} & \multicolumn{3}{c}{$c_{\mathrm{lat}}$ (within $e(\BPfive)$)} & \\
\cmidrule(lr){4-6}\cmidrule(lr){7-9}\cmidrule(lr){10-12}
Code & $p$ (\%) & Dec. & RBP-1 / ref. & RBP-5 / ref. & Ref.\ ($\mu$s) & setting & mean / ref. & Red. & setting & mean / p99 vs ref. & Saved & p99 Saved\\
\midrule
BB72 & 0.1 & sep & 0.14 / 0.31 & 0.55 / 0.68 & 0.959 / 2.13 & (1,16,9) & 0.14 & 8.9 & (2,16,10) & 0.23 / 0.41 & 57.4 & 40.0 \\
BB72 & 0.1 & joint & 0.31 / 0.58 & 1.00 / 1.00 & 0.959 / 2.13 & (1,16,9) & 0.31 & 18.5 & (2,16,3) & 0.44 / 0.67 & 56.2 & 33.1 \\
BB72 & 0.2 & sep & 0.16 / 0.46 & 0.58 / 0.81 & 1.25 / 2.54 & (1,16,9) & 0.16 & 17.8 & (1,16,9) & 0.16 / 0.45 & 72.2 & 44.0 \\
BB72 & 0.2 & joint & 0.34 / 0.54 & 1.00 / 1.00 & 1.25 / 2.54 & (1,16,8) & 0.34 & 27.3 & (1,16,6) & 0.34 / 0.50 & 66.0 & 49.5 \\
BB144 & 0.2 & sep & 0.11 / 0.21 & 0.44 / 0.62 & 3.00 / 6.80 & (1,16,10) & 0.11 & 62.8 & (1,16,3) & 0.10 / 0.18 & 77.5 & 71.4 \\
BB144 & 0.2 & joint & 0.24 / 0.37 & 1.00 / 1.00 & 3.00 / 6.80 & (1,16,8) & 0.23 & 69.8 & (1,8,2) & 0.22 / 0.23 & 77.8 & 77.1 \\
BB144 & 0.3 & sep & 0.16 / 0.40 & 0.64 / 1.33 & 4.49 / 15.0 & (1,16,10) & 0.16 & 57.5 & (1,16,4) & 0.12 / 0.17 & 81.8 & 87.2 \\
BB144 & 0.3 & joint & 0.24 / 0.34 & 1.00 / 1.00 & 4.49 / 15.0 & (1,16,10) & 0.23 & 51.2 & (1,16,6) & 0.20 / 0.18 & 79.7 & 81.6 \\
BB144 & 0.4 & joint & 0.26 / 0.27 & 1.00 / 1.00 & 11.5 / 112 & (2,16,4) & 0.25 & 65.0 & (1,16,2) & 0.11 / 0.04 & 88.9 & 95.9 \\
BB288$^\ddagger$ & 0.3 & sep & 0.37 / 0.52 & 1.00 / 1.00 & 2.14 / 8.43 & (1,16,10) & 0.36 & 91.3 & (1,16,1) & 0.30 / 0.16 & 70.2 & 83.9 \\
BB288$^\ddagger$ & 0.4 & sep & 0.48 / 0.58 & 1.00 / 1.00 & 5.26 / 41.3 & (2,16,7) & 0.46 & 89.1 & (1,16,1) & 0.20 / 0.08 & 79.8 & 91.7 \\
BB288 & 0.5 & sep & 0.69 / 1.15 & 1.11 / 1.15 & 27.4 / 356 & (5,16,3) & 0.53 & 80.3 & (1,16,1) & 0.15 / 0.12 & 86.4 & 89.9 \\
BB288 & 0.5 & joint & 0.42 / 0.40 & 1.00 / 1.00 & 27.4 / 356 & (5,16,1) & 0.24 & 93.9 & (1,16,1) & 0.08 / 0.03 & 92.2 & 96.9 \\
Surface$^\ddagger$ & 0.1 & sep & 0.21 / 0.40 & 1.00 / 1.00 & 0.438 / 2.15 & (1,16,11) & 0.21 & 82.1 & (1,16,4) & 0.20 / 0.39 & 80.0 & 60.9 \\
Surface & 0.2 & sep & 0.14 / 0.25 & 0.59 / 0.67 & 1.39 / 7.31 & (1,16,10) & 0.14 & 66.4 & (1,16,3) & 0.12 / 0.12 & 80.6 & 82.1 \\
Surface & 0.2 & joint & 0.17 / 0.33 & 1.00 / 1.00 & 1.39 / 7.31 & (1,16,9) & 0.16 & 74.5 & (1,16,1) & 0.13 / 0.13 & 86.9 & 86.7 \\
Surface & 0.3 & sep & 0.16 / 0.26 & 0.62 / 0.69 & 2.36 / 14.7 & (1,16,10) & 0.15 & 55.1 & (1,16,3) & 0.11 / 0.09 & 82.1 & 86.8 \\
Surface & 0.3 & joint & 0.20 / 0.35 & 1.00 / 1.00 & 2.36 / 14.7 & (1,16,7) & 0.16 & 57.9 & (1,16,1) & 0.12 / 0.07 & 88.1 & 92.5 \\
Surface & 0.4 & joint & 0.22 / 0.33 & 1.00 / 1.00 & 4.13 / 30.3 & (2,16,4) & 0.21 & 58.4 & (1,16,2) & 0.11 / 0.07 & 89.3 & 92.9 \\
Surface & 0.5 & joint & 0.23 / 0.31 & 1.00 / 1.00 & 7.50 / 63.4 & (2,16,4) & 0.20 & 55.5 & (1,16,1) & 0.08 / 0.04 & 92.3 & 96.4 \\
 
\bottomrule
\end{tabular}}
\end{table}

\begin{figure}[!htp]
\centering
\includegraphics[width=\linewidth]{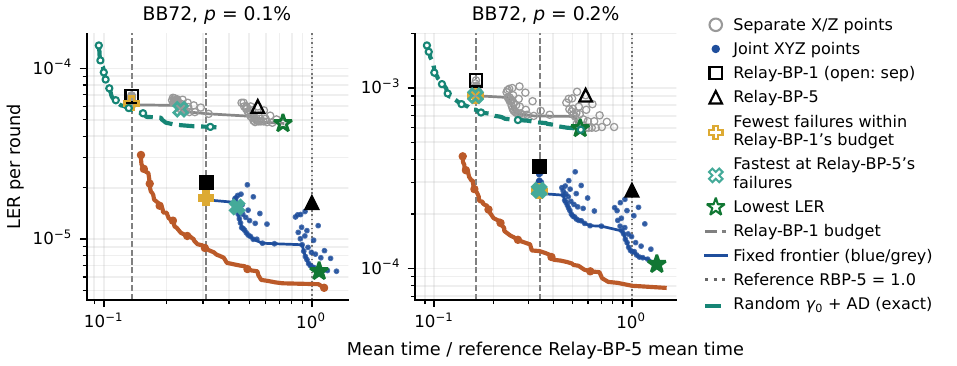}
\caption{BB72, ASAP7 model: LER versus mean time relative to joint Relay-BP-5 at each $p$ (1.0). Its modelled mean times are 0.959~$\mu$s and 1.25~$\mu$s at $p=0.1\%$ and $0.2\%$, respectively; multiply panel x-coordinates by the corresponding time to obtain $\mu$s. Grey and blue lines connect the separate and joint \emph{fixed-depth} frontiers; green dashed (separate X/Z) and orange solid (joint XYZ) show minimum-weight random-$\gamma_0$ plus adaptive-depth frontiers scored in ASIC cycle order. The joint frontiers contain 73 points at $p=0.1\%$ and 64 at $p=0.2\%$. At joint $p=0.1\%$, an advanced point reaches the same LER per round as fixed $(5,16,13)$ in 0.525~$\mu$s versus 1.040~$\mu$s modelled mean time (50\% less). Open grey: separate; filled blue: joint. Squares: Relay-BP-1; triangles: Relay-BP-5; plus: lowest LER within the same-mode Relay-BP-1 time; cross: fastest at no higher LER than same-mode Relay-BP-5; stars: lowest fixed-depth LER.}
\label{fig:hw-bb72}

\par\medskip
\includegraphics[width=\linewidth]{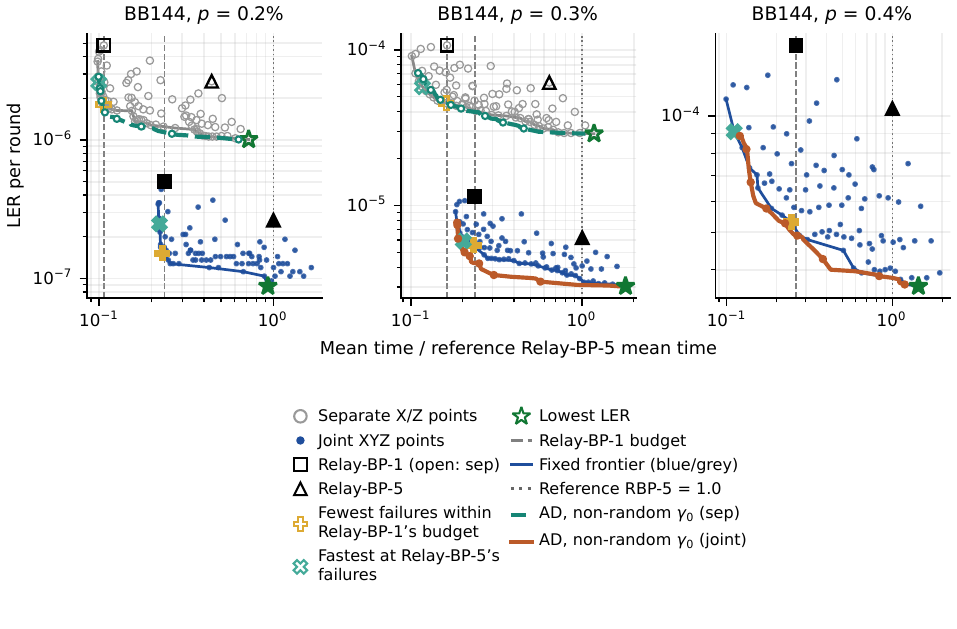}
\caption{BB144, ASAP7 model: joint Relay-BP-5 is 1.0 at each $p$; separate points share that denominator. Its modelled mean times are 3.00~$\mu$s, 4.49~$\mu$s and 11.5~$\mu$s at $p=0.2\%$, $0.3\%$ and $0.4\%$, respectively; multiply panel x-coordinates by the corresponding time to obtain $\mu$s. Green dashed (separate) and orange solid (joint, where available) frontiers show scored adaptive-depth configurations with non-random $\gamma_0$. Other markers as in \cref{fig:hw-bb72}.}
\label{fig:hw-bb144}
\end{figure}

\begin{figure}[!htp]
\centering
\includegraphics[width=\linewidth]{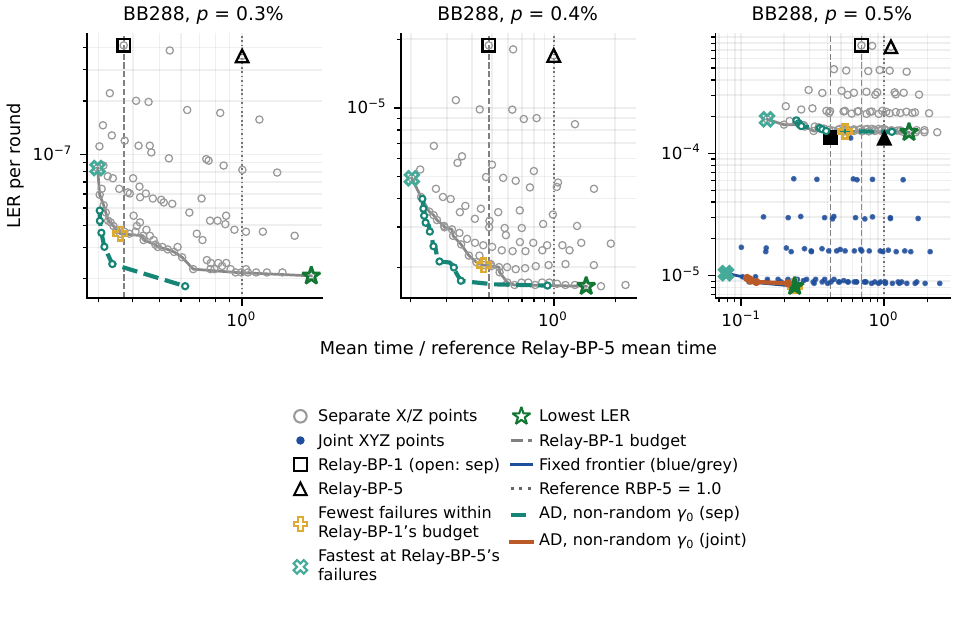}
\caption{BB288, ASAP7 model: separate Relay-BP-5 is 1.0 at $p=0.3$ and $0.4\%$ (no joint timing); joint Relay-BP-5 is 1.0 at $p=0.5\%$, with separate points on that same scale. The modelled mean times at 1.0 are 2.14~$\mu$s, 5.26~$\mu$s and 27.4~$\mu$s at $p=0.3\%$, $0.4\%$ and $0.5\%$, respectively; multiply panel x-coordinates by the corresponding time to obtain $\mu$s. Green dashed (separate, all $p$) and orange solid (joint $p=0.5\%$) curves are non-random-$\gamma_0$ adaptive-depth frontiers. At $p=0.3$ and $0.4\%$ the advanced LER uses the latency-replay subset ($\ddagger$ in \cref{tab:asap7-all}), not the larger fixed-depth LER sample.}
\label{fig:hw-bb288}
\end{figure}
\FloatBarrier

\begin{figure}[H]
\centering
\includegraphics[width=\linewidth]{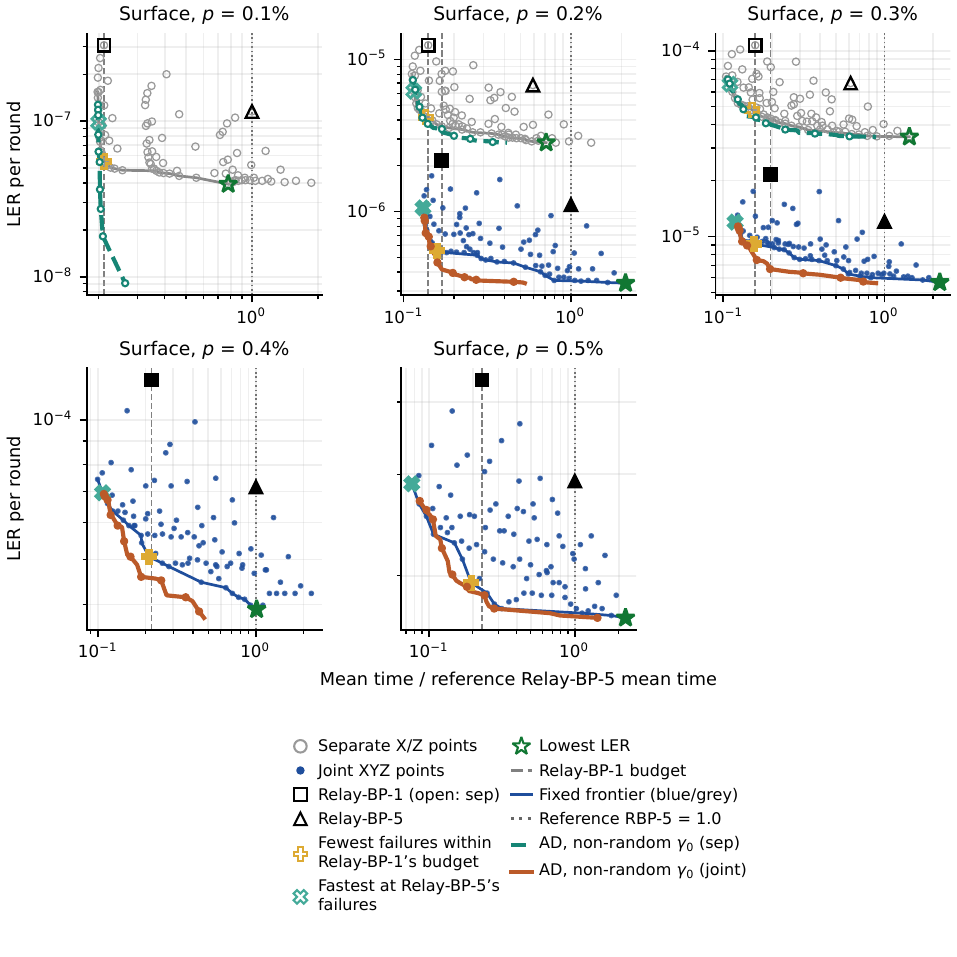}
\caption{Surface code $d=11$, ASAP7 model: separate Relay-BP-5 is 1.0 at $p=0.1\%$ (no joint timing); joint Relay-BP-5 is 1.0 at $p=0.2$--$0.5\%$, with separate points on the same scale where available. The modelled mean times at 1.0 are 0.438~$\mu$s, 1.39~$\mu$s, 2.36~$\mu$s, 4.13~$\mu$s and 7.50~$\mu$s at $p=0.1\%$, $0.2\%$, $0.3\%$, $0.4\%$ and $0.5\%$, respectively; multiply panel x-coordinates by the corresponding time to obtain $\mu$s. Green dashed (separate) and orange solid (joint) frontiers show available non-random-$\gamma_0$ adaptive-depth cycle replays. Separate $p=0.1\%$ uses a latency-replay subset ($\ddagger$ in \cref{tab:asap7-all}); joint $p=0.2\%$ uses all fixed-depth settings and an adaptive frontier scored in ASIC cycle order on the same complete archive.}
\label{fig:hw-surface}
\end{figure}

\FloatBarrier

\section{A100 GPU frontiers and detailed results}\label{app:gpu}
\subsection{Full A100 selection table}\label{app:gpu-table}

\Cref{tab:gpu} gives the selected settings on every timed code, $p$ and
decoding mode. Times are measured batch-1 A100 times for both \DAPBP{}
and the re-implemented Cascade reference, with \DAPBP{} means shifted to the
accuracy study's mean iterations as described in \cref{sec:latmodels}; Cascade's $P_L$ is the
published value. Only minimum-weight advanced settings are
eligible for the \DAPBP{} frontiers.

\begin{table}[H]
\centering\small
\setlength{\tabcolsep}{2.5pt}
\caption{Measured A100 batch-1 time $T$ (mean $\mu$s per shot) for \DAPBP{} and the re-implemented Cascade network; $P_L$ is per logical observable per round. \DAPBP{} uses its own study circuits and shots, and selections use only timed minimum-weight settings ($c_{\mathrm{err}}$, $c_{\mathrm{lat}}$ fixed depth). Red.\ and Saved as in \cref{tab:asap7}. Cascade $P_L$ is Gu et al.'s published value; its time is our re-implemented network's measured A100 batch-1 latency (for BB288, the $L=14$ architecture timed with untrained weights, which do not affect latency). No batched time is shown.}
\label{tab:gpu}
\resizebox{\linewidth}{!}{%
\begin{tabular}{lrlrrrrcrrcrrcrrrr}
\toprule
& & & \multicolumn{2}{c}{Relay-BP-1} & \multicolumn{2}{c}{Relay-BP-5} & \multicolumn{2}{c}{$c_{\mathrm{err}}$} & & \multicolumn{2}{c}{$c_{\mathrm{lat}}$} & & \multicolumn{2}{c}{Most accurate timed} & \multicolumn{2}{c}{Cascade}\\
\cmidrule(lr){4-5}\cmidrule(lr){6-7}\cmidrule(lr){8-10}\cmidrule(lr){11-13}\cmidrule(lr){14-16}\cmidrule(lr){17-18}
Code & $p$ (\%) & Dec. & $T$ & $P_L$ & $T$ & $P_L$ & setting & $T$ & Red. & setting & $T$ & Saved & setting & $T$ & $P_L$ & published $P_L$ & $T$ batch 1\\
\midrule
BB72 & 0.1 & joint & 188 & $8.9{\times}10^{-7}$ & 531 & $6.8{\times}10^{-7}$ & (1,1,1) & 188 & -- & (2,8,3) & 473 & 11.1 & adaptive & 2,109 & $2.2{\times}10^{-7}$ & $8.2{\times}10^{-7}$ & 2,497 \\
BB72 & 0.1 & sep & 83.6 & $2.9{\times}10^{-6}$ & 254 & $2.5{\times}10^{-6}$ & (1,1,1) & 83.6 & -- & (2,16,10) & 230 & 9.5 & adaptive & 303 & $1.9{\times}10^{-6}$ & $8.2{\times}10^{-7}$ & 2,497 \\
BB72 & 0.2 & joint & 278 & $1.5{\times}10^{-5}$ & 723 & $1.1{\times}10^{-5}$ & (1,1,1) & 278 & -- & (2,4,3) & 588 & 18.7 & adaptive & 3,406 & $3.3{\times}10^{-6}$ & $1.0{\times}10^{-5}$ & 2,497 \\
BB72 & 0.2 & sep & 114 & $4.6{\times}10^{-5}$ & 329 & $3.8{\times}10^{-5}$ & (1,1,1) & 114 & -- & (1,16,16) & 221 & 32.9 & (5,16,8) & 552 & $2.5{\times}10^{-5}$ & $1.0{\times}10^{-5}$ & 2,497 \\
BB144 & 0.2 & joint & 757 & $2.2{\times}10^{-8}$ & 3,366 & $1.2{\times}10^{-8}$ & (1,1,1) & 757 & -- & (1,4,2) & 1,358 & 59.6 & (5,16,8) & 18,407 & $3.2{\times}10^{-9}$ & $1.6{\times}10^{-8}$ & 2,602 \\
BB144 & 0.2 & sep & 208 & $2.0{\times}10^{-7}$ & 774 & $1.1{\times}10^{-7}$ & (1,1,1) & 208 & -- & (1,4,3) & 286 & 63.1 & (5,16,16) & 3,625 & $4.2{\times}10^{-8}$ & $1.6{\times}10^{-8}$ & 2,602 \\
BB144 & 0.3 & joint & 1,141 & $4.7{\times}10^{-7}$ & 4,653 & $2.6{\times}10^{-7}$ & (1,1,1) & 1,141 & -- & (5,1,1) & 4,653 & 0.0 & (5,16,16) & 55,434 & $1.3{\times}10^{-7}$ & $3.5{\times}10^{-7}$ & 2,602 \\
BB144 & 0.3 & sep & 422 & $4.4{\times}10^{-6}$ & 2,007 & $2.6{\times}10^{-6}$ & (1,1,1) & 422 & -- & (1,8,4) & 732 & 63.5 & (5,16,16) & 9,099 & $1.2{\times}10^{-6}$ & $3.5{\times}10^{-7}$ & 2,602 \\
BB144 & 0.4 & joint & 3,248 & $6.3{\times}10^{-6}$ & 13,539 & $4.4{\times}10^{-6}$ & (1,4,1) & 3,133 & 22.2 & (1,4,2) & 4,547 & 66.4 & (5,16,14) & 117,730 & $1.5{\times}10^{-6}$ & $5.3{\times}10^{-6}$ & 2,602 \\
BB288 & 0.3 & sep & 820 & $1.7{\times}10^{-8}$ & 2,138 & $1.5{\times}10^{-8}$ & (1,2,1) & 726 & 46.2 & (1,2,1) & 726 & 66.1 & (5,16,16) & 17,743 & $8.6{\times}10^{-10}$ & $1.7{\times}10^{-9}$ & 3,148 \\
BB288 & 0.4 & sep & 2,622 & $7.8{\times}10^{-7}$ & 5,233 & $7.1{\times}10^{-7}$ & (1,8,1) & 2,422 & 71.5 & (1,2,1) & 1,783 & 65.9 & (5,16,16) & 53,221 & $7.0{\times}10^{-8}$ & $5.9{\times}10^{-8}$ & 3,148 \\
BB288 & 0.5 & joint & 21,914 & $5.6{\times}10^{-6}$ & 55,047 & $5.6{\times}10^{-6}$ & (1,1,1) & 21,914 & -- & (1,2,1) & 21,992 & 60.0 & (5,16,16) & 2,199,484 & $3.6{\times}10^{-7}$ & $2.3{\times}10^{-6}$ & 3,148 \\
BB288 & 0.5 & sep & 21,843 & $3.2{\times}10^{-5}$ & 33,712 & $3.1{\times}10^{-5}$ & (1,16,1) & 21,138 & 75.2 & (1,4,1) & 13,699 & 59.4 & (5,16,16) & 295,136 & $6.2{\times}10^{-6}$ & $2.3{\times}10^{-6}$ & 3,148 \\
Surface & 0.2 & joint & 181 & $1.1{\times}10^{-6}$ & 998 & $5.5{\times}10^{-7}$ & (1,2,1) & 180 & 20.6 & (1,4,3) & 243 & 75.6 & (5,16,16) & 6,385 & $1.7{\times}10^{-7}$ & $1.7{\times}10^{-7}$ & 961 \\
Surface & 0.2 & sep & 135 & $6.2{\times}10^{-6}$ & 481 & $3.4{\times}10^{-6}$ & (1,4,1) & 127 & 14.6 & (1,8,3) & 155 & 67.8 & (5,16,13) & 832 & $1.4{\times}10^{-6}$ & $1.7{\times}10^{-7}$ & 961 \\
Surface & 0.3 & joint & 357 & $1.1{\times}10^{-5}$ & 1,729 & $6.0{\times}10^{-6}$ & (1,4,1) & 325 & 29.1 & (1,8,2) & 454 & 73.7 & (5,16,16) & 11,547 & $2.8{\times}10^{-6}$ & -- & 961 \\
Surface & 0.3 & sep & 245 & $5.4{\times}10^{-5}$ & 866 & $3.3{\times}10^{-5}$ & (1,16,1) & 242 & 32.1 & (1,16,3) & 256 & 70.5 & (5,16,16) & 2,903 & $1.7{\times}10^{-5}$ & -- & 961 \\
Surface & 0.4 & joint & 692 & $6.1{\times}10^{-5}$ & 3,072 & $3.6{\times}10^{-5}$ & (1,8,1) & 650 & 37.0 & (1,8,2) & 756 & 75.4 & (5,16,10) & 9,329 & $2.0{\times}10^{-5}$ & -- & 961 \\
Surface & 0.4 & sep & 433 & $2.8{\times}10^{-4}$ & 1,515 & $1.9{\times}10^{-4}$ & (1,16,5) & 422 & 43.7 & (1,16,3) & 375 & 75.2 & adaptive & 1,510 & $1.0{\times}10^{-4}$ & -- & 961 \\
Surface & 0.5 & joint & 1,312 & $2.2{\times}10^{-4}$ & 5,587 & $1.5{\times}10^{-4}$ & (1,8,2) & 1,195 & 40.1 & (1,8,2) & 1,195 & 78.6 & (5,16,16) & 38,027 & $8.5{\times}10^{-5}$ & -- & 961 \\
Surface & 0.5 & sep & 675 & $8.2{\times}10^{-4}$ & 2,304 & $5.4{\times}10^{-4}$ & (1,16,6) & 642 & 39.7 & (1,16,4) & 555 & 75.9 & (5,16,10) & 3,097 & $3.8{\times}10^{-4}$ & -- & 961 \\
 
\bottomrule
\end{tabular}}
\end{table}

\subsection{Other codes and physical error rates}\label{app:gpu-other}

\paragraph{Width is not free on one GPU.} On one A100, all $K$ lanes
share the device. The time per BP iteration grows from 10.1~$\mu$s to
30.8~$\mu$s on BB72 with joint XYZ decoding, 8.9~$\mu$s to 26.5~$\mu$s on surface code with joint XYZ decoding and
15.5~$\mu$s to 92.5~$\mu$s on BB144 with joint XYZ decoding between $K=1$ and 16. When BP
converges quickly (BB72 and BB144 at $p\le0.3\%$), no timed
$K>1$ setting beats Relay-BP-1 within its GPU time. \DAPBP{} still
reaches Relay-BP-5's accuracy 10--33\% faster on BB72 and 60--64\%
faster on BB144 where more than 15 settings were timed.

\paragraph{Longer BP chains favour racing.} Within Relay-BP-1's GPU
time, \DAPBP{} removes 15--44\% of its failures on the surface code,
46--75\% on BB288 with separate X/Z decoding and 22\% on BB144 with joint XYZ decoding
at $p=0.4\%$. It reaches Relay-BP-5's accuracy 59--79\% faster
on BB144 with joint XYZ decoding at $p=0.4\%$, BB288 and the surface code. These gains are measured against
Relay-BP baselines on the same samples.

\begin{figure}[H]
\centering
\includegraphics[width=\linewidth]{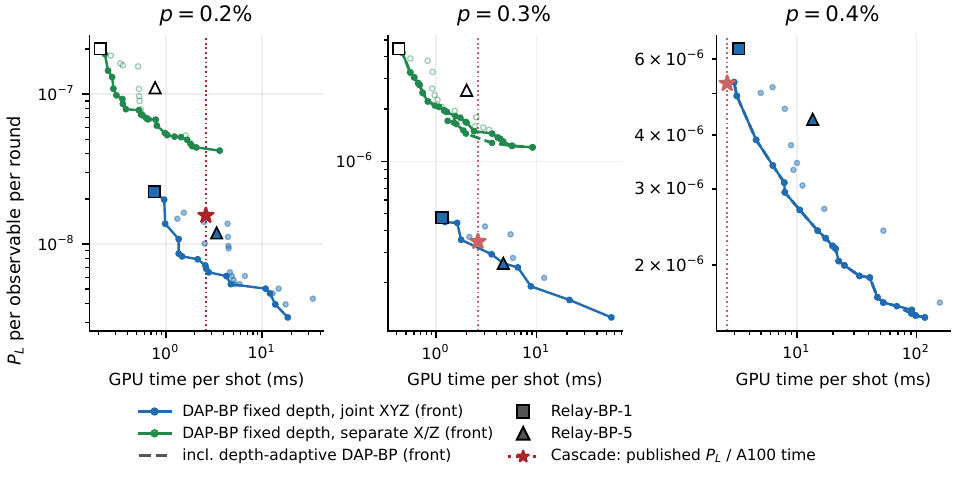}
\caption{BB144 on the A100: $P_L$ versus measured batch-1 time at $p=0.2$, $0.3$ and $0.4\%$. Solid lines connect the fixed-depth frontier; dashed lines include scored, timed minimum-weight advanced settings. Joint $p=0.3\%$ uses 15 standard settings. Red stars mark the published Cascade $P_L$ at our re-implemented network's measured A100 batch-1 time.}
\label{fig:gpu-bb144}
\end{figure}

\begin{figure}[H]
\centering
\includegraphics[width=\linewidth]{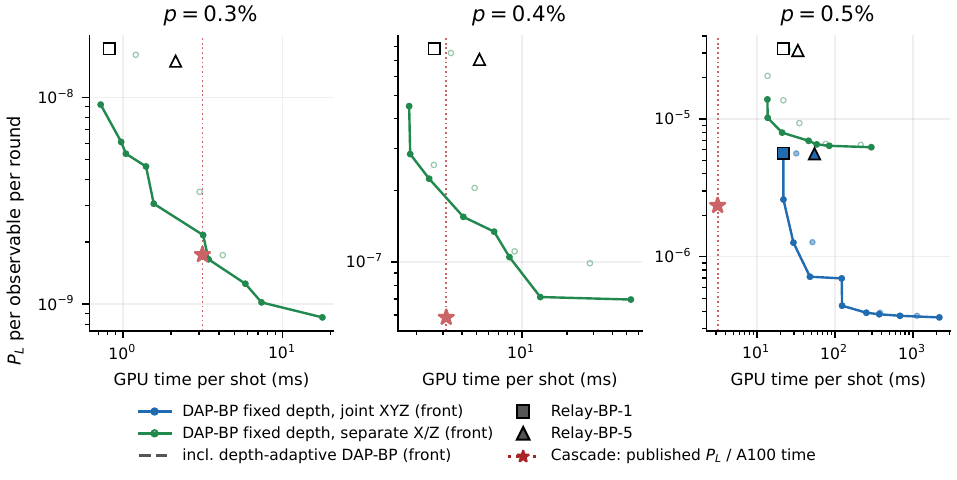}
\caption{BB288 on the A100: $p=0.3$, $0.4$ and $0.5\%$ (15 standard settings). Cascade's batch-1 time uses a re-implemented $L=14$ architecture with untrained weights, which do not affect latency; its plotted $P_L$ is the published value.}
\label{fig:gpu-bb288}
\end{figure}

\begin{figure}[H]
\centering
\includegraphics[width=\linewidth]{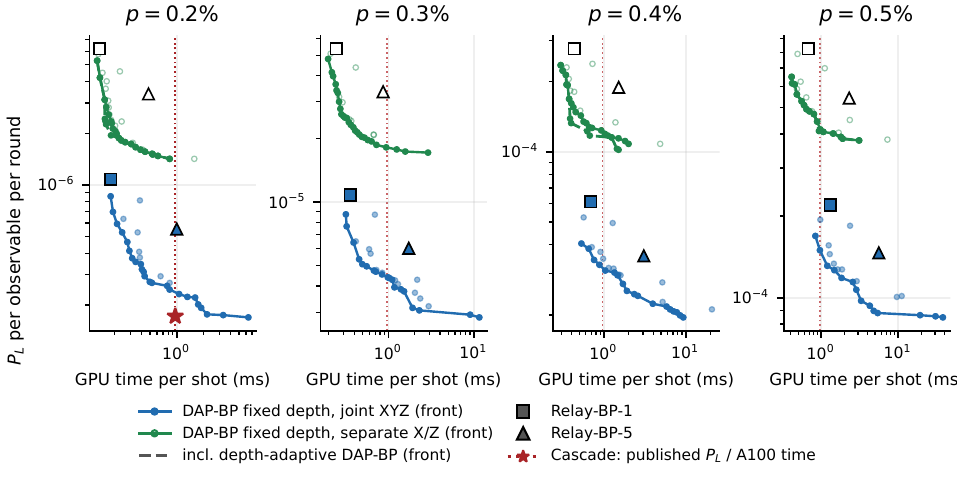}
\caption{Surface code $d=11$ on the A100: $p=0.2$--$0.5\%$ (separate: memory X + Z at $p\le0.3\%$, Choi re-decodes at $p\ge0.4\%$). The red star at $p=0.2\%$ pairs Cascade's published $P_L$ with our A100 batch-1 time; at other $p$ only its measured batch-1 time is marked because no published $P_L$ exists.}
\label{fig:gpu-surface}
\end{figure}

\subsection{Platform interpretation}\label{app:gpu-platform}

\DAPBP{} requires sequential BP iterations. On the A100 each
iteration contains two message-passing phases separated by a
device-wide barrier, costing 6~$\mu$s--25~$\mu$s at $K=1$; fp16 is
1.2--1.9 times slower than int32 fixed point because this is
compare-select-add work rather than tensor-core multiplication.
A dedicated engine removes the barriers, so the same Relay-BP-1
settings run about 770--1,070 times faster in the ASAP7 cycle model
than on this GPU (BB144 with joint XYZ decoding at $p=0.3\%$: 1.06~$\mu$s against
1,141~$\mu$s; surface code with joint XYZ decoding at $p=0.3\%$: 0.46~$\mu$s against
357~$\mu$s).

\section{Selections for every population}\label{app:alg-tables}
The reduction and saving columns below use
\begin{align*}
S_{\mathrm{LER}}&=1-e(c_{\mathrm{err}})/e(\BPone),&
S_{\mathrm{lat}}&=1-L(c_{\mathrm{lat}})/L(\BPfive).
\end{align*}
The displayed percentages are $100S_{\mathrm{LER}}$ and $100S_{\mathrm{lat}}$.
For the restricted-$Q$ comparison in \cref{tab:restrict}, the selected
configurations are recomputed within each allowed grid, with the
Relay-BP baselines retained.

\begin{table}[H]
\centering\small
\setlength{\tabcolsep}{2.5pt}
\caption{Separate X/Z decoding: baselines and selected settings. LER per round; $L$ is mean critical-path iterations. Red.\ is $S_{\mathrm{LER}}$ and Saved is $S_{\mathrm{lat}}$, in percent. Rows marked $\dagger$ re-decode the joint Choi shots with basis-filtered decoders.}
\label{tab:alg-sep}
\resizebox{\linewidth}{!}{%
\begin{tabular}{lrrrrrcrrcrrcr}
\toprule
& & \multicolumn{2}{c}{Relay-BP-1} & \multicolumn{2}{c}{Relay-BP-5} & \multicolumn{3}{c}{$c_{\mathrm{err}}$ (within $L(\BPone)$)} & \multicolumn{3}{c}{$c_{\mathrm{lat}}$ (within $e(\BPfive)$)} & \multicolumn{2}{c}{$c_{\mathrm{best}}$}\\
\cmidrule(lr){3-4}\cmidrule(lr){5-6}\cmidrule(lr){7-9}\cmidrule(lr){10-12}\cmidrule(lr){13-14}
Code & $p$ (\%) & LER & $L$ & LER & $L$ & setting & LER & Red. & setting & $L$ & Saved & setting & LER\\
\midrule
BB72 & 0.1 & $6.9{\times}10^{-5}$ & 6.7 & $6.0{\times}10^{-5}$ & 26.1 & (1,16,9) & $6.2{\times}10^{-5}$ & 8.9 & (2,16,10) & 11.0 & 57.7 & (5,16,16) & $4.8{\times}10^{-5}$ \\
BB72 & 0.2 & $1.1{\times}10^{-3}$ & 13.1 & $9.1{\times}10^{-4}$ & 43.9 & (1,16,9) & $9.0{\times}10^{-4}$ & 17.8 & (1,16,9) & 13.0 & 70.4 & (5,16,8) & $6.0{\times}10^{-4}$ \\
BB144 & 0.2 & $4.8{\times}10^{-6}$ & 23.0 & $2.7{\times}10^{-6}$ & 94.9 & (1,16,10) & $1.8{\times}10^{-6}$ & 62.8 & (1,16,3) & 21.2 & 77.7 & (5,16,16) & $1.0{\times}10^{-6}$ \\
BB144 & 0.3 & $1.1{\times}10^{-4}$ & 59.3 & $6.2{\times}10^{-5}$ & 232.2 & (1,16,10) & $4.5{\times}10^{-5}$ & 57.5 & (1,16,4) & 41.2 & 82.2 & (5,16,16) & $2.9{\times}10^{-5}$ \\
BB288 & 0.3 & $4.1{\times}10^{-7}$ & 64.3 & $3.6{\times}10^{-7}$ & 163.8 & (1,16,10) & $3.6{\times}10^{-8}$ & 91.3 & (1,16,1) & 50.6 & 69.1 & (5,16,16) & $2.1{\times}10^{-8}$ \\
BB288 & 0.4 & $1.9{\times}10^{-5}$ & 217.3 & $1.7{\times}10^{-5}$ & 438.7 & (2,16,7) & $2.0{\times}10^{-6}$ & 89.1 & (1,16,1) & 88.4 & 79.9 & (5,16,14) & $1.7{\times}10^{-6}$ \\
BB288 & 0.5 & $7.7{\times}10^{-4}$ & 1,660 & $7.5{\times}10^{-4}$ & 2,654 & (5,16,3) & $1.5{\times}10^{-4}$ & 80.3 & (1,16,1) & 359.6 & 86.5 & (5,16,13) & $1.5{\times}10^{-4}$ \\
Surface & 0.1 & $3.1{\times}10^{-7}$ & 6.0 & $1.2{\times}10^{-7}$ & 31.1 & (1,16,11) & $5.5{\times}10^{-8}$ & 82.1 & (1,16,4) & 5.4 & 82.7 & (5,16,4) & $3.9{\times}10^{-8}$ \\
Surface & 0.2 & $1.2{\times}10^{-5}$ & 18.1 & $6.8{\times}10^{-6}$ & 76.8 & (1,16,10) & $4.2{\times}10^{-6}$ & 66.4 & (1,16,3) & 14.0 & 81.8 & (5,16,13) & $2.8{\times}10^{-6}$ \\
Surface & 0.3 & $1.1{\times}10^{-4}$ & 39.0 & $6.7{\times}10^{-5}$ & 150.9 & (1,16,10) & $4.8{\times}10^{-5}$ & 55.1 & (1,16,3) & 25.8 & 82.9 & (5,16,16) & $3.4{\times}10^{-5}$ \\

Surface$^\dagger$ & 0.4 & $5.5{\times}10^{-4}$ & 74.5 & $3.8{\times}10^{-4}$ & 271.2 & (2,16,5) & $2.6{\times}10^{-4}$ & 51.9 & (1,16,3) & 41.8 & 84.6 & (5,16,10) & $2.2{\times}10^{-4}$ \\
Surface$^\dagger$ & 0.5 & $1.6{\times}10^{-3}$ & 121.1 & $1.1{\times}10^{-3}$ & 420.6 & (2,16,6) & $8.3{\times}10^{-4}$ & 49.1 & (1,16,4) & 65.7 & 84.4 & (5,16,10) & $7.5{\times}10^{-4}$ \\
 
\bottomrule
\end{tabular}}
\end{table}

\begin{table}[H]
\centering\small
\setlength{\tabcolsep}{2.5pt}
\caption{Joint XYZ decoding, same columns as \cref{tab:alg-sep}.}
\label{tab:alg-joint}
\resizebox{\linewidth}{!}{%
\begin{tabular}{lrrrrrcrrcrrcr}
\toprule
& & \multicolumn{2}{c}{Relay-BP-1} & \multicolumn{2}{c}{Relay-BP-5} & \multicolumn{3}{c}{$c_{\mathrm{err}}$ (within $L(\BPone)$)} & \multicolumn{3}{c}{$c_{\mathrm{lat}}$ (within $e(\BPfive)$)} & \multicolumn{2}{c}{$c_{\mathrm{best}}$}\\
\cmidrule(lr){3-4}\cmidrule(lr){5-6}\cmidrule(lr){7-9}\cmidrule(lr){10-12}\cmidrule(lr){13-14}
Code & $p$ (\%) & LER & $L$ & LER & $L$ & setting & LER & Red. & setting & $L$ & Saved & setting & LER\\
\midrule
BB72 & 0.1 & $2.1{\times}10^{-5}$ & 18.4 & $1.6{\times}10^{-5}$ & 52.6 & (1,16,9) & $1.7{\times}10^{-5}$ & 18.5 & (2,16,3) & 23.4 & 55.6 & (5,16,13) & $6.5{\times}10^{-6}$ \\
BB72 & 0.2 & $3.7{\times}10^{-4}$ & 28.9 & $2.7{\times}10^{-4}$ & 76.1 & (1,16,8) & $2.7{\times}10^{-4}$ & 27.3 & (1,16,6) & 28.7 & 62.3 & (5,16,16) & $1.1{\times}10^{-4}$ \\
BB72 & 0.3 & $2.4{\times}10^{-3}$ & 38.8 & $1.8{\times}10^{-3}$ & 96.7 & (1,16,10) & $1.6{\times}10^{-3}$ & 33.8 & (1,16,2) & 37.1 & 61.6 & (5,16,16) & $9.3{\times}10^{-4}$ \\
BB144 & 0.2 & $5.0{\times}10^{-7}$ & 51.9 & $2.6{\times}10^{-7}$ & 216.6 & (1,16,8) & $1.5{\times}10^{-7}$ & 69.8 & (1,8,2) & 48.1 & 77.8 & (5,16,8) & $8.8{\times}10^{-8}$ \\
BB144 & 0.3 & $1.1{\times}10^{-5}$ & 80.1 & $6.2{\times}10^{-6}$ & 337.0 & (1,16,10) & $5.5{\times}10^{-6}$ & 51.2 & (1,16,6) & 67.8 & 79.9 & (5,16,16) & $3.0{\times}10^{-6}$ \\
BB144 & 0.4 & $1.5{\times}10^{-4}$ & 238.0 & $1.0{\times}10^{-4}$ & 902.7 & (2,16,4) & $5.3{\times}10^{-5}$ & 65.0 & (1,16,2) & 97.5 & 89.2 & (5,16,14) & $3.6{\times}10^{-5}$ \\
BB288 & 0.5 & $1.3{\times}10^{-4}$ & 924.0 & $1.3{\times}10^{-4}$ & 2,185 & (5,16,1) & $8.2{\times}10^{-6}$ & 93.9 & (1,16,1) & 167.6 & 92.3 & (5,16,1) & $8.2{\times}10^{-6}$ \\
Surface & 0.2 & $2.2{\times}10^{-6}$ & 18.4 & $1.1{\times}10^{-6}$ & 118.4 & (1,16,9) & $5.5{\times}10^{-7}$ & 74.5 & (1,16,1) & 12.9 & 89.1 & (5,16,16) & $3.4{\times}10^{-7}$ \\
Surface & 0.3 & $2.2{\times}10^{-5}$ & 41.9 & $1.2{\times}10^{-5}$ & 217.8 & (2,16,3) & $8.7{\times}10^{-6}$ & 59.7 & (1,16,1) & 23.0 & 89.4 & (5,16,16) & $5.7{\times}10^{-6}$ \\
Surface & 0.4 & $1.2{\times}10^{-4}$ & 87.3 & $7.2{\times}10^{-5}$ & 399.9 & (2,16,4) & $5.1{\times}10^{-5}$ & 58.4 & (1,16,2) & 39.9 & 90.0 & (5,16,10) & $3.9{\times}10^{-5}$ \\
Surface & 0.5 & $4.4{\times}10^{-4}$ & 172.4 & $2.9{\times}10^{-4}$ & 744.8 & (2,16,4) & $1.9{\times}10^{-4}$ & 55.5 & (1,16,1) & 53.4 & 92.8 & (5,16,16) & $1.7{\times}10^{-4}$ \\
 
\bottomrule
\end{tabular}}
\end{table}

\section{Hard-deadline analysis}\label{app:deadline}\label{sec:deadline}
A real-time decoder has a fixed time per decode: a shot that has not been decoded by the deadline counts as a failure, whatever the decoder would eventually have returned. Mean iterations therefore understate the cost of a heavy tail. We replayed the stored trajectories of 19{} archives (separate and joint, all four codes) to record, for each shot, both its critical-path iterations and whether it is decoded correctly, and computed the exact failure rate under a hard deadline of $D$ iterations: a shot fails if it is decoded wrongly or needs at least $D$ iterations. Every replayed configuration reproduces its published failure count, mean and maximum iterations.

\begin{figure}[H]
\centering
\includegraphics[width=\linewidth]{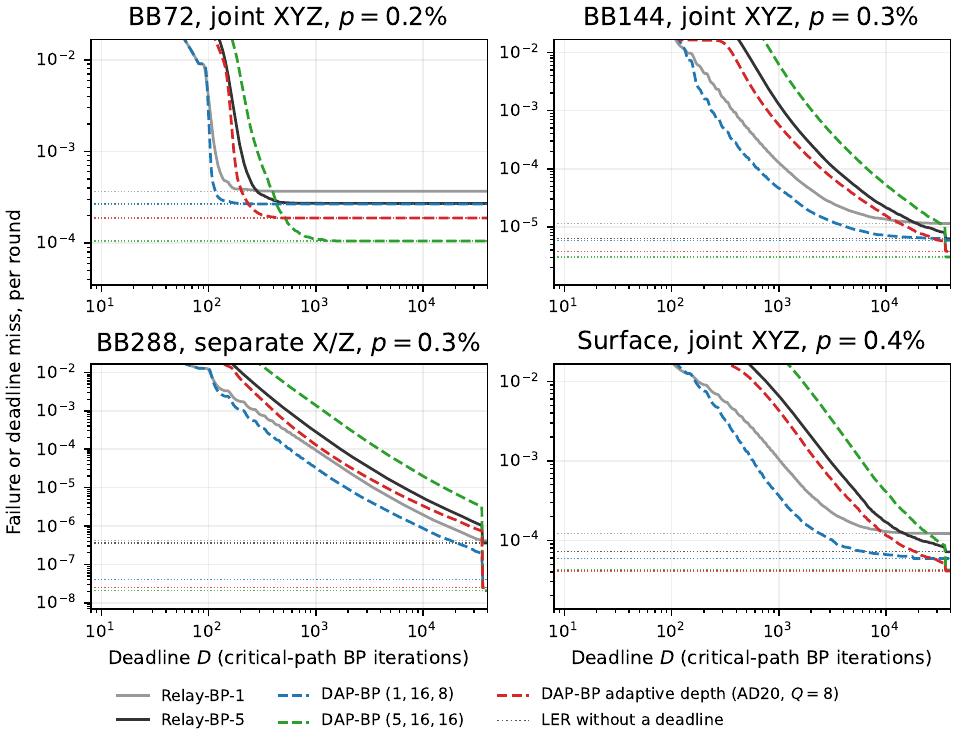}
\caption{Failure rate per round under a hard deadline of $D$ critical-path BP iterations: a shot fails if it is decoded wrongly or needs at least $D$ iterations. Computed from the stored per-shot outcomes at the plotted deadline-bin edges. Dotted lines: error rate without a deadline. AD20: adaptive depth at $Q=8$ that continues decodes whose stage-1 quorum arrives at or after a threshold targeting 20\% escalation from $M=1$ to $M_2=5$. The abrupt late drop of the green $(5,16,16)$ curve is from otherwise-correct cap-limited shots completing, not a change in its final LER; binning places the last plotted edge about 0.2\% beyond the recorded maximum.}
\label{fig:deadline}
\end{figure}

\paragraph{Shallow \DAPBP{} can avoid deadline failures that serial depth incurs.} \Cref{fig:deadline} compares Relay-BP-1 and Relay-BP-5 with shallow $(1,16,8)$, deep $(5,16,16)$ and adaptive depth (AD20 at $Q=8$); \cref{tab:deadline} reports every replayed population. At a 300-iteration deadline on BB144 with joint XYZ decoding at $p=0.3\%$, $(1,16,8)$ has a failure-or-deadline-miss rate per round of $5.15\times10^{-4}$ versus $1.69\times10^{-3}$ for Relay-BP-1 (70\% lower). Relay-BP-5's rate is $3.71\times10^{-2}$: many samples it would eventually decode correctly do not finish by that deadline. Very short deadlines can instead favour Relay-BP-1, as the full table shows.

\paragraph{Depth can still help when the first leg already succeeds.} On BB72 with separate X/Z decoding at $p=0.1\%$, AD20 reaches Relay-BP-5's no-deadline LER at a 48\% shorter iteration deadline than fixed $(5,16,16)$. The best rule changes with the deadline, as shown by the other code/$p$ curves in \cref{fig:deadline} and \cref{tab:deadline}. Rare cap-limited samples that will eventually decode correctly set the deadline needed to reach the final LER on larger codes; a hardware deadline must therefore be sized from the selected setting's tail (\cref{sec:asap7}).

The high-deadline drop of the $(5,16,16)$ curve in \cref{fig:deadline}
is a completion-time effect. For BB288 with separate X/Z decoding at $p=0.3\%$, the
failure-or-miss rate per round is $3.18\times10^{-6}$ at the plotted edge
$D=35{,}452$ and falls to its no-deadline LER $2.07\times10^{-8}$
(99.35\% lower) when otherwise-correct cap-limited decodes finish. Above
64 iterations, the replay stores approximately 2\%-wide bins: the last
plotted edge exceeds the recorded maximum critical path by about 0.2\%.
The final LER does not change.
\begin{table}[H]
\centering\small
\setlength{\tabcolsep}{3pt}
\caption{Failure rate per round under a hard deadline of 300 and 1,000 critical-path BP iterations. DAP-BP is the best of $(1,16,8)$, $(5,16,16)$ and adaptive depth (AD20, $Q=8$) at that deadline.}
\label{tab:deadline}
\resizebox{\linewidth}{!}{%
\begin{tabular}{llrrrrrrr}
\toprule
& & & \multicolumn{3}{c}{$D=300$} & \multicolumn{3}{c}{$D=1{,}000$}\\
\cmidrule(lr){4-6}\cmidrule(lr){7-9}
Code & Dec. & $p$ (\%) & Relay-BP-1 & Relay-BP-5 & \DAPBP{} & Relay-BP-1 & Relay-BP-5 & \DAPBP{}\\
\midrule
BB72 & sep & 0.1 & $6.9{\times}10^{-5}$ & $6.5{\times}10^{-5}$ & $5.2{\times}10^{-5}$ & $6.9{\times}10^{-5}$ & $6.0{\times}10^{-5}$ & $4.9{\times}10^{-5}$ \\
BB72 & sep & 0.2 & $1.1{\times}10^{-3}$ & $1.2{\times}10^{-3}$ & $7.1{\times}10^{-4}$ & $1.1{\times}10^{-3}$ & $9.1{\times}10^{-4}$ & $6.2{\times}10^{-4}$ \\
BB72 & joint & 0.1 & $2.1{\times}10^{-5}$ & $1.9{\times}10^{-5}$ & $1.1{\times}10^{-5}$ & $2.1{\times}10^{-5}$ & $1.6{\times}10^{-5}$ & $6.5{\times}10^{-6}$ \\
BB72 & joint & 0.2 & $3.7{\times}10^{-4}$ & $3.5{\times}10^{-4}$ & $2.1{\times}10^{-4}$ & $3.7{\times}10^{-4}$ & $2.7{\times}10^{-4}$ & $1.1{\times}10^{-4}$ \\
BB144 & sep & 0.2 & $1.5{\times}10^{-4}$ & $1.2{\times}10^{-3}$ & $8.2{\times}10^{-5}$ & $2.7{\times}10^{-5}$ & $1.2{\times}10^{-4}$ & $1.4{\times}10^{-5}$ \\
BB144 & sep & 0.3 & $1.7{\times}10^{-3}$ & $9.4{\times}10^{-3}$ & $1.2{\times}10^{-3}$ & $4.3{\times}10^{-4}$ & $1.7{\times}10^{-3}$ & $2.4{\times}10^{-4}$ \\
BB144 & joint & 0.3 & $1.7{\times}10^{-3}$ & $3.7{\times}10^{-2}$ & $5.2{\times}10^{-4}$ & $1.3{\times}10^{-4}$ & $1.3{\times}10^{-3}$ & $4.6{\times}10^{-5}$ \\
BB144 & joint & 0.4 & $1.0{\times}10^{-2}$ & $6.3{\times}10^{-2}$ & $6.8{\times}10^{-3}$ & $2.5{\times}10^{-3}$ & $1.3{\times}10^{-2}$ & $1.4{\times}10^{-3}$ \\
BB288 & sep & 0.3 & $8.1{\times}10^{-4}$ & $3.8{\times}10^{-3}$ & $3.8{\times}10^{-4}$ & $9.4{\times}10^{-5}$ & $2.8{\times}10^{-4}$ & $3.3{\times}10^{-5}$ \\
BB288 & sep & 0.4 & $6.8{\times}10^{-3}$ & $1.8{\times}10^{-2}$ & $4.8{\times}10^{-3}$ & $1.6{\times}10^{-3}$ & $3.4{\times}10^{-3}$ & $8.2{\times}10^{-4}$ \\
BB288 & sep & 0.5 & $2.8{\times}10^{-2}$ & $4.3{\times}10^{-2}$ & $2.6{\times}10^{-2}$ & $1.4{\times}10^{-2}$ & $2.1{\times}10^{-2}$ & $1.1{\times}10^{-2}$ \\
Surface & sep & 0.1 & $5.8{\times}10^{-5}$ & $5.0{\times}10^{-4}$ & $1.8{\times}10^{-5}$ & $5.0{\times}10^{-6}$ & $3.3{\times}10^{-5}$ & $2.4{\times}10^{-6}$ \\
Surface & sep & 0.2 & $4.7{\times}10^{-4}$ & $3.0{\times}10^{-3}$ & $1.9{\times}10^{-4}$ & $5.8{\times}10^{-5}$ & $3.1{\times}10^{-4}$ & $2.4{\times}10^{-5}$ \\
Surface & sep & 0.3 & $1.7{\times}10^{-3}$ & $9.2{\times}10^{-3}$ & $8.0{\times}10^{-4}$ & $2.8{\times}10^{-4}$ & $1.2{\times}10^{-3}$ & $1.1{\times}10^{-4}$ \\

Surface & sep$^\dagger$ & 0.4 & $4.6{\times}10^{-3}$ & $2.0{\times}10^{-2}$ & $2.5{\times}10^{-3}$ & $1.1{\times}10^{-3}$ & $3.7{\times}10^{-3}$ & $4.6{\times}10^{-4}$ \\
Surface & sep$^\dagger$ & 0.5 & $9.3{\times}10^{-3}$ & $3.5{\times}10^{-2}$ & $5.1{\times}10^{-3}$ & $2.6{\times}10^{-3}$ & $7.9{\times}10^{-3}$ & $1.2{\times}10^{-3}$ \\
Surface & joint & 0.3 & $2.2{\times}10^{-3}$ & $1.6{\times}10^{-2}$ & $1.1{\times}10^{-3}$ & $2.7{\times}10^{-4}$ & $2.0{\times}10^{-3}$ & $7.9{\times}10^{-5}$ \\
Surface & joint & 0.4 & $5.8{\times}10^{-3}$ & $3.2{\times}10^{-2}$ & $3.6{\times}10^{-3}$ & $1.0{\times}10^{-3}$ & $6.6{\times}10^{-3}$ & $3.7{\times}10^{-4}$ \\
Surface & joint & 0.5 & $1.2{\times}10^{-2}$ & $5.0{\times}10^{-2}$ & $9.0{\times}10^{-3}$ & $3.1{\times}10^{-3}$ & $1.6{\times}10^{-2}$ & $1.3{\times}10^{-3}$ \\
 
\bottomrule
\end{tabular}}
\end{table}

\section{Quorum sweep}\label{app:qsweep}

\begin{table}[H]
\centering\small
\setlength{\tabcolsep}{3pt}
\caption{LER per round / mean critical-path iterations at $M=1$, $K=16$ for selected $Q$.}
\label{tab:qsw}
\resizebox{\linewidth}{!}{%
\begin{tabular}{llrrrrrrr}
\toprule
Code & Dec. & $p$ (\%) & $Q=1$ & $Q=2$ & $Q=4$ & $Q=8$ & $Q=12$ & $Q=16$\\
\midrule
BB72 & sep & 0.1 & $6.6{\times}10^{-5}$ / 6.6 & $6.7{\times}10^{-5}$ / 6.6 & $6.6{\times}10^{-5}$ / 6.6 & $6.3{\times}10^{-5}$ / 6.6 & $6.1{\times}10^{-5}$ / 6.7 & $6.2{\times}10^{-5}$ / 6.8 \\
BB72 & joint & 0.1 & $1.9{\times}10^{-5}$ / 18.3 & $1.9{\times}10^{-5}$ / 18.3 & $1.8{\times}10^{-5}$ / 18.3 & $1.7{\times}10^{-5}$ / 18.3 & $1.7{\times}10^{-5}$ / 18.4 & $1.7{\times}10^{-5}$ / 18.7 \\
BB72 & sep & 0.2 & $9.9{\times}10^{-4}$ / 12.8 & $9.8{\times}10^{-4}$ / 12.9 & $9.6{\times}10^{-4}$ / 12.9 & $9.2{\times}10^{-4}$ / 13.0 & $9.1{\times}10^{-4}$ / 13.2 & $9.0{\times}10^{-4}$ / 13.9 \\
BB72 & joint & 0.2 & $3.0{\times}10^{-4}$ / 28.4 & $2.9{\times}10^{-4}$ / 28.5 & $2.8{\times}10^{-4}$ / 28.6 & $2.7{\times}10^{-4}$ / 28.8 & $2.6{\times}10^{-4}$ / 29.1 & $2.6{\times}10^{-4}$ / 30.3 \\
BB72 & joint & 0.3 & $1.8{\times}10^{-3}$ / 37.0 & $1.7{\times}10^{-3}$ / 37.1 & $1.7{\times}10^{-3}$ / 37.5 & $1.7{\times}10^{-3}$ / 38.2 & $1.6{\times}10^{-3}$ / 39.3 & $1.6{\times}10^{-3}$ / 43.6 \\
BB144 & sep & 0.2 & $3.7{\times}10^{-6}$ / 20.8 & $2.9{\times}10^{-6}$ / 21.0 & $2.3{\times}10^{-6}$ / 21.4 & $1.9{\times}10^{-6}$ / 22.3 & $1.7{\times}10^{-6}$ / 23.7 & $1.6{\times}10^{-6}$ / 28.3 \\
BB144 & joint & 0.2 & $3.4{\times}10^{-7}$ / 47.2 & $2.7{\times}10^{-7}$ / 47.5 & $2.2{\times}10^{-7}$ / 48.2 & $1.5{\times}10^{-7}$ / 50.1 & $1.5{\times}10^{-7}$ / 53.5 & $1.3{\times}10^{-7}$ / 63.9 \\
BB144 & sep & 0.3 & $9.1{\times}10^{-5}$ / 35.1 & $7.1{\times}10^{-5}$ / 37.1 & $5.8{\times}10^{-5}$ / 41.2 & $4.7{\times}10^{-5}$ / 51.6 & $4.4{\times}10^{-5}$ / 67.8 & $4.3{\times}10^{-5}$ / 115.4 \\
BB144 & joint & 0.3 & $9.1{\times}10^{-6}$ / 60.5 & $7.8{\times}10^{-6}$ / 61.8 & $6.7{\times}10^{-6}$ / 64.4 & $5.9{\times}10^{-6}$ / 72.5 & $5.4{\times}10^{-6}$ / 86.4 & $5.1{\times}10^{-6}$ / 132.6 \\
BB144 & joint & 0.4 & $1.1{\times}10^{-4}$ / 86.5 & $9.1{\times}10^{-5}$ / 97.5 & $7.3{\times}10^{-5}$ / 122.0 & $6.5{\times}10^{-5}$ / 186.9 & $5.6{\times}10^{-5}$ / 289.3 & $5.8{\times}10^{-5}$ / 597.8 \\
BB288 & sep & 0.3 & $8.4{\times}10^{-8}$ / 50.6 & $5.9{\times}10^{-8}$ / 51.6 & $5.2{\times}10^{-8}$ / 53.5 & $4.0{\times}10^{-8}$ / 58.6 & $3.6{\times}10^{-8}$ / 67.7 & $3.0{\times}10^{-8}$ / 103.9 \\
BB288 & sep & 0.4 & $4.9{\times}10^{-6}$ / 88.4 & $4.1{\times}10^{-6}$ / 98.6 & $3.2{\times}10^{-6}$ / 119.0 & $2.7{\times}10^{-6}$ / 169.2 & $2.4{\times}10^{-6}$ / 252.4 & $2.4{\times}10^{-6}$ / 547.0 \\
BB288 & sep & 0.5 & $1.9{\times}10^{-4}$ / 359.6 & $1.8{\times}10^{-4}$ / 519.5 & $1.7{\times}10^{-4}$ / 780.6 & $1.6{\times}10^{-4}$ / 1,318 & $1.6{\times}10^{-4}$ / 2,050 & $1.6{\times}10^{-4}$ / 4,039 \\
BB288 & joint & 0.5 & $1.0{\times}10^{-5}$ / 167.6 & $9.8{\times}10^{-6}$ / 220.2 & $9.3{\times}10^{-6}$ / 331.2 & $9.3{\times}10^{-6}$ / 627.3 & $9.1{\times}10^{-6}$ / 1,144 & $8.9{\times}10^{-6}$ / 2,918 \\
Surface & sep & 0.1 & $1.5{\times}10^{-7}$ / 5.3 & $1.4{\times}10^{-7}$ / 5.3 & $9.8{\times}10^{-8}$ / 5.4 & $6.5{\times}10^{-8}$ / 5.6 & $5.4{\times}10^{-8}$ / 6.2 & $4.8{\times}10^{-8}$ / 8.3 \\
Surface & sep & 0.2 & $8.0{\times}10^{-6}$ / 13.5 & $7.3{\times}10^{-6}$ / 13.7 & $5.6{\times}10^{-6}$ / 14.3 & $4.6{\times}10^{-6}$ / 16.1 & $4.0{\times}10^{-6}$ / 19.5 & $3.5{\times}10^{-6}$ / 31.7 \\
Surface & joint & 0.2 & $1.1{\times}10^{-6}$ / 12.9 & $9.2{\times}10^{-7}$ / 13.2 & $7.5{\times}10^{-7}$ / 13.9 & $5.9{\times}10^{-7}$ / 16.1 & $5.4{\times}10^{-7}$ / 20.1 & $5.4{\times}10^{-7}$ / 33.7 \\
Surface & sep & 0.3 & $7.3{\times}10^{-5}$ / 24.1 & $7.0{\times}10^{-5}$ / 24.9 & $6.0{\times}10^{-5}$ / 26.8 & $5.0{\times}10^{-5}$ / 32.7 & $4.4{\times}10^{-5}$ / 43.2 & $4.2{\times}10^{-5}$ / 80.8 \\

Surface & joint & 0.3 & $1.2{\times}10^{-5}$ / 23.0 & $1.1{\times}10^{-5}$ / 24.1 & $9.5{\times}10^{-6}$ / 26.7 & $9.2{\times}10^{-6}$ / 34.2 & $9.2{\times}10^{-6}$ / 47.5 & $8.6{\times}10^{-6}$ / 93.4 \\
Surface & sep$^\dagger$ & 0.4 & $4.3{\times}10^{-4}$ / 37.4 & $3.8{\times}10^{-4}$ / 39.5 & $3.2{\times}10^{-4}$ / 44.7 & $3.0{\times}10^{-4}$ / 59.8 & $2.8{\times}10^{-4}$ / 85.9 & $2.7{\times}10^{-4}$ / 176.1 \\
Surface & joint & 0.4 & $7.4{\times}10^{-5}$ / 36.7 & $7.0{\times}10^{-5}$ / 39.9 & $6.4{\times}10^{-5}$ / 47.1 & $5.9{\times}10^{-5}$ / 67.2 & $5.7{\times}10^{-5}$ / 103.2 & $5.5{\times}10^{-5}$ / 227.3 \\
Surface & sep$^\dagger$ & 0.5 & $1.2{\times}10^{-3}$ / 52.2 & $1.1{\times}10^{-3}$ / 55.9 & $1.0{\times}10^{-3}$ / 65.7 & $9.6{\times}10^{-4}$ / 92.9 & $9.4{\times}10^{-4}$ / 139.3 & $8.9{\times}10^{-4}$ / 305.6 \\
Surface & joint & 0.5 & $2.9{\times}10^{-4}$ / 53.4 & $2.7{\times}10^{-4}$ / 60.7 & $2.4{\times}10^{-4}$ / 77.4 & $2.3{\times}10^{-4}$ / 123.6 & $2.1{\times}10^{-4}$ / 207.3 & $2.0{\times}10^{-4}$ / 490.9 \\
 
\bottomrule
\end{tabular}}
\end{table}

\section{Additional algorithmic analysis}\label{app:analysis}

\subsection{Code size and search depth}\label{app:alg-observations}
\paragraph{The gain grows with code size.} BB288 benefits when a single trajectory fails to converge. At joint $p=0.5\%$, $(5,16,1)$ has LER per round $8.18\times10^{-6}$ against Relay-BP-1's $1.34\times10^{-4}$ (94\% lower) at 54\% of its mean iterations. Even first-success racing $(1,16,1)$ can reach Relay-BP-5's LER quickly there.

\paragraph{Depth $M$ rises with $p$.} Within Relay-BP-1's budget the selected setting uses $M=1$ at low $p$, $M=2$ once BP needs several relay legs (surface $p\ge0.3\%$ on the Choi shots, BB144 with joint XYZ decoding at $p=0.4\%$, BB288 with separate X/Z decoding at $p=0.4\%$), and $M=5$ at BB288 $p=0.5\%$. Near-tied candidates become common as $p$ rises, so one more convergence per lane pays.

\paragraph{The most accurate settings are deep and wide.} Without a budget, the lowest LER comes from $M=5$, $K=16$ and mostly $Q\ge 9$, but these settings can take substantially more mean iterations than Relay-BP-1. \Cref{sec:hw} prices them in time.

\subsection{Role of the quorum}\label{sec:q}
\begin{figure}[t]
\centering
\includegraphics[width=\linewidth]{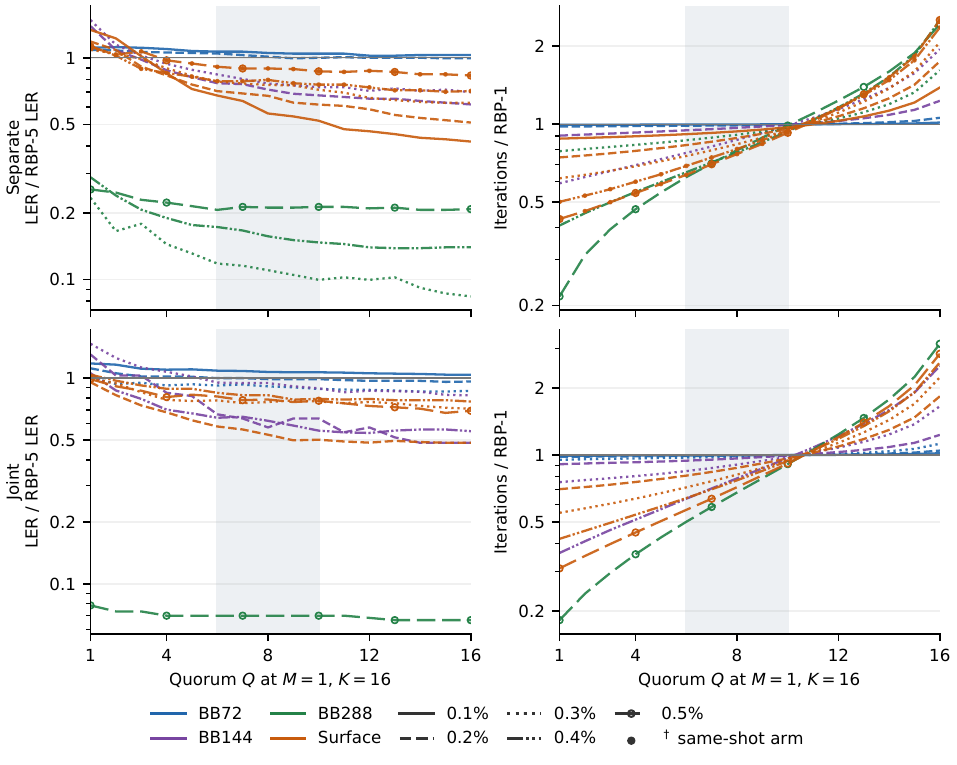}
\caption{Effect of the quorum at $M=1$, $K=16$ in every population. Left: LER relative to Relay-BP-5 (at or below 1 meets its LER budget). Right: mean critical-path iterations relative to Relay-BP-1 (at or below 1 meets its iteration budget). Top: separate X/Z; bottom: joint XYZ. Colour encodes the code and line style $p$. The shaded band is $6\le Q\le 10$.}
\label{fig:qsweep}
\end{figure}

\paragraph{One operating region meets both budgets.} The two selection rules pick different settings, but a band of settings meets both budgets at once (\cref{tab:region}). $(1,16,Q)$ with $6\le Q\le 10$ has no higher LER than Relay-BP-5 and no greater mean iterations than Relay-BP-1 in 20 of the 23{} populations, and the band is wider on most of them (for example $1\le Q\le10$ on every BB288 population). \Cref{fig:qsweep} shows why: at $M=1$, $K=16$, LER falls steeply from $Q=1$ to $Q\approx8$ and flattens, while the mean iterations stay nearly flat up to $Q\approx 8$--10 and rise sharply as $Q$ approaches $K$. The three exceptions are all BB72. At $p=0.1\%$ no fixed-depth setting meets both budgets in either mode, although advanced settings do (\cref{fig:alg-bb72}), and at $p=0.2\%$ with separate decoding only $Q=9$--10 does.

\paragraph{First-success racing leaves accuracy on the table.} \Cref{tab:restrict} repeats both selections with $Q=1$ or restricted to powers of two. First-success racing ($Q=1$) keeps most of the gain only on BB288, where single trajectories often fail to converge at all; on BB144 and the surface code it gives up a large part of the failure reduction. The power-of-two grid $Q\in\{1,2,4,8,16\}$ reaches most of the all-$Q$ gain.

\paragraph{Speed and accuracy want different quorums.} On BB144 and the surface code the fastest settings at Relay-BP-5's LER use $Q=1$--6, and the lowest-LER settings within Relay-BP-1's budget use $Q=3$--11. Past a knee, $Q$ buys little: on BB144 with joint XYZ decoding at $p=0.4\%$ with $M=5$, $K=16$, moving from $Q=1$ to $Q=4$ lowers LER per round from $4.86\times10^{-5}$ to $3.93\times10^{-5}$ (19\% lower), but waiting for later returns increases mean iterations. Thus $Q$ can be a runtime control alongside $M$: the former changes the number of returns awaited, and the latter changes each lane's depth.

\begin{table}[H]
\centering\small
\caption{Quorums $Q$ for which $(1,16,Q)$ meets both budgets: no higher LER than Relay-BP-5 and no greater mean iterations than Relay-BP-1 on matched samples.}
\label{tab:region}
\begin{tabular}{llll}
\toprule
Code & $p$ (\%) & Separate X/Z & Joint XYZ\\
\midrule
BB72 & 0.1 & none & none \\
BB72 & 0.2 & 9--10 & 6--10 \\
BB72 & 0.3 & -- & 2--10 \\
BB144 & 0.2 & 3--10 & 4--10 \\
BB144 & 0.3 & 4--10 & 6--10 \\
BB144 & 0.4 & -- & 2--10 \\
BB288 & 0.3 & 1--10 & -- \\
BB288 & 0.4 & 1--10 & -- \\
BB288 & 0.5 & 1--10 & 1--10 \\
Surface & 0.1 & 4--11 & -- \\
Surface & 0.2 & 3--10 & 1--10 \\
Surface & 0.3 & 3--10 & 1--10 \\
Surface & 0.4 & 3--10$^\dagger$ & 2--10 \\
Surface & 0.5 & 4--10$^\dagger$ & 1--10 \\
 
\bottomrule
\end{tabular}
\end{table}

\begin{table}[H]
\centering\small
\setlength{\tabcolsep}{3.5pt}
\caption{Iteration saving within the Relay-BP-5 LER budget ($S_{\mathrm{lat}}$) and LER reduction within the Relay-BP-1 iteration budget ($S_{\mathrm{LER}}$), in percent, when $Q$ is restricted. A value of 0.0 means only the baseline is admissible.}
\label{tab:restrict}
\resizebox{\linewidth}{!}{%
\begin{tabular}{llrrrrrrr}
\toprule
& & & \multicolumn{2}{c}{All $Q\le K$} & \multicolumn{2}{c}{$Q\in\{1,2,4,8,16\}$} & \multicolumn{2}{c}{$Q=1$ only}\\
\cmidrule(lr){4-5}\cmidrule(lr){6-7}\cmidrule(lr){8-9}
Code & Dec. & $p$ (\%) & $S_{\mathrm{lat}}$ & $S_{\mathrm{LER}}$ & $S_{\mathrm{lat}}$ & $S_{\mathrm{LER}}$ & $S_{\mathrm{lat}}$ & $S_{\mathrm{LER}}$\\
\midrule
BB72 & sep & 0.1 & 57.7 & 8.9 & 38.5 & 8.3 & 21.2 & 3.2 \\
BB72 & joint & 0.1 & 55.6 & 18.5 & 54.9 & 18.2 & 24.8 & 10.3 \\
BB72 & sep & 0.2 & 70.4 & 17.8 & 68.4 & 16.4 & 29.7 & 10.3 \\
BB72 & joint & 0.2 & 62.3 & 27.3 & 62.2 & 27.3 & 54.2 & 17.9 \\
BB72 & joint & 0.3 & 61.6 & 33.8 & 61.6 & 31.9 & 54.5 & 24.6 \\
BB144 & sep & 0.2 & 77.7 & 62.8 & 77.5 & 60.5 & 70.0 & 23.6 \\
BB144 & joint & 0.2 & 77.8 & 69.8 & 77.8 & 69.8 & 71.1 & 31.7 \\
BB144 & sep & 0.3 & 82.2 & 57.5 & 82.2 & 55.8 & 53.7 & 32.8 \\
BB144 & joint & 0.3 & 79.9 & 51.2 & 78.5 & 48.3 & 76.0 & 19.7 \\
BB144 & joint & 0.4 & 89.2 & 65.0 & 89.2 & 65.0 & 85.3 & 57.1 \\
BB288 & sep & 0.3 & 69.1 & 91.3 & 69.1 & 90.4 & 69.1 & 85.4 \\
BB288 & sep & 0.4 & 79.9 & 89.1 & 79.9 & 89.0 & 79.9 & 88.0 \\
BB288 & sep & 0.5 & 86.5 & 80.3 & 86.5 & 80.1 & 86.5 & 80.1 \\
BB288 & joint & 0.5 & 92.3 & 93.9 & 92.3 & 93.9 & 92.3 & 93.9 \\
Surface & sep & 0.1 & 82.7 & 82.1 & 82.7 & 78.9 & 47.7 & 49.9 \\
Surface & sep & 0.2 & 81.8 & 66.4 & 81.4 & 63.2 & 56.1 & 35.2 \\
Surface & joint & 0.2 & 89.1 & 74.5 & 89.1 & 72.8 & 89.1 & 51.1 \\
Surface & sep & 0.3 & 82.9 & 55.1 & 82.2 & 54.6 & 79.2 & 40.7 \\

Surface & joint & 0.3 & 89.4 & 59.7 & 89.4 & 57.9 & 89.4 & 48.4 \\
Surface & sep$^\dagger$ & 0.4 & 84.6 & 51.9 & 83.5 & 51.1 & 82.4 & 34.4 \\
Surface & joint & 0.4 & 90.0 & 58.4 & 90.0 & 58.4 & 86.8 & 48.2 \\
Surface & sep$^\dagger$ & 0.5 & 84.4 & 49.1 & 84.4 & 42.2 & 69.8 & 28.2 \\
Surface & joint & 0.5 & 92.8 & 55.5 & 92.8 & 55.5 & 92.8 & 36.9 \\
 
\bottomrule
\end{tabular}}
\end{table}

\subsection{Joint versus separate decoding}\label{sec:jointsep}
\paragraph{Joint decoding is the larger accuracy lever, and \DAPBP{} composes with it.} \Cref{tab:jointsep} compares the two modes. On paired surface-code Choi samples at $p=0.4\%$, Relay-BP-1 with joint XYZ decoding has LER per round $1.34\times10^{-4}$ against $5.50\times10^{-4}$ for separate X/Z decoding (76\% lower){}. On the BB codes the two modes are compared on independent samples of the same configuration. A decoder using separate X/Z decoding cannot see that one $Y$ fault flips both an X and a Z check.

\paragraph{The iteration cost of joint decoding is moderate.} At Relay-BP-1, joint decoding needs about the same iterations as separate decoding on the surface code, 1.4--2.3 times on BB144 and 2.2--2.8 times on BB72; on BB288 at $p=0.5\%$ it needs fewer, because separate BP needs many relay legs near threshold. A joint \DAPBP{} setting within the joint Relay-BP-1 budget is more accurate than every separate setting: at BB144 $p=0.3\%$, joint $(1,16,10)$ reaches $5.5\times10^{-6}$ LER per round with 82\% fewer mean critical-path iterations than the most accurate of all 93 separate settings, whose LER is $2.9\times10^{-5}$. The \DAPBP{} gains of \cref{sec:alg-front} carry over to joint decoding with larger iteration savings (78--93\% against 69--87\%, excluding BB72).

\begin{table}[H]
\centering\small
\setlength{\tabcolsep}{4pt}
\caption{Joint XYZ versus separate X/Z decoding. Top: surface code $d=11$ on paired Choi samples; LER values are per round. Bottom: BB codes and independent surface studies with the same configuration, showing joint/separate LER ratios and Relay-BP-1 mean-iteration ratios.}
\label{tab:jointsep}
\resizebox{\linewidth}{!}{%
\begin{tabular}{llll}
\toprule
\multicolumn{4}{l}{\emph{Paired (same samples)}}\\
$p$ (\%) & Sep./joint LER, 45 settings & Relay-BP-1: joint / sep. LER & $(1,16,4)$: joint / sep. LER\\
\midrule

0.4 & 3.88--7.08 (median 5.08) & $1.3{\times}10^{-4}$ / $5.5{\times}10^{-4}$ & $6.3{\times}10^{-5}$ / $3.2{\times}10^{-4}$\\
\midrule
\multicolumn{4}{l}{\emph{Independent samples}}\\
Code & $p$ (\%) & Joint / separate LER: Relay-BP-1 / -5 / best & $L(\BPone)$: joint / sep.\\
\midrule
BB72 & 0.1 & 0.31 / 0.27 / 0.14 & 2.8$\times$ \\
BB72 & 0.2 & 0.33 / 0.30 / 0.18 & 2.2$\times$ \\
BB144 & 0.2 & 0.10 / 0.10 / 0.09 & 2.3$\times$ \\
BB144 & 0.3 & 0.11 / 0.10 / 0.10 & 1.4$\times$ \\
BB288 & 0.5 & 0.17 / 0.18 / 0.05 & 0.6$\times$ \\
Surface & 0.2 & 0.17 / 0.16 / 0.12 & 1.0$\times$ \\
 
\bottomrule
\end{tabular}}
\end{table}

\subsection{Depth adaptation and lane diversity}\label{sec:adv-results}
\paragraph{The lane-agreement share predicts where width helps.} \Cref{tab:diversity} lists the share of Relay-BP-1 failures on which all 16 non-random-$\gamma_0$ lanes return the same wrong answer. On BB72 the first leg converges for 95--99.7\% of lanes, and 54--85\% of failures are of this kind: no quorum of non-random-$\gamma_0$ lanes can fix them, which is why fixed-depth \DAPBP{} lowers LER within Relay-BP-1's budget by only 9\% and 27\% on these two archives (\cref{tab:alg-sep,tab:alg-joint}). On BB144 and the surface code the share is 12--32\%, because the random later legs already diversify the lanes. The share predicts where random-$\gamma_0$ lanes help.

\begin{table}[H]
\centering\footnotesize
\setlength{\tabcolsep}{3pt}
\caption{Lane diversity of the non-random-$\gamma_0$ lanes at $M=1$, $K=16$, and the outcome of prespecified minimum-weight random-$\gamma_0$ configuration C2.}
\label{tab:diversity}
\begin{tabular}{lrrl}
\toprule
Archive & First leg converges & All lanes agree on failures & Random-$\gamma_0$ C2\\
\midrule
BB72, separate X/Z decoding, $p=0.1\%$ & 99.7\% & 85\% & pass\\
BB72, joint XYZ decoding, $p=0.2\%$ & 94.7\% & 54\% & pass\\
Surface $d=7$, separate X/Z decoding, $p=0.1\%$ & 99.7\% & 32\% & fail\\
BB144, separate X/Z decoding, $p=0.2\%$ & 98.2\% & 30\% & fail\\
BB144, joint XYZ decoding, $p=0.3\%$ & 76.0\% & 12\% & --\\
BB144, joint XYZ decoding, $p=0.4\%$ & 55.4\% & 24\% & fail\\
\bottomrule
\end{tabular}
\end{table}

\paragraph{Random-$\gamma_0$ lanes fix the duplicate-lane problem of short codes.} The prespecified minimum-weight configuration C2, fixed on one BB72 archive, uses $M=1$, $K=16$, two lanes with non-random $\gamma_0$, fourteen with random $\gamma_0$, and $Q=11$. We tested it unchanged on four subsequent BB72 archives, including joint $p=0.3\%$; it meets both prespecified criteria (no higher LER than $(1,16,16)$ and no more iterations than Relay-BP-1) on every test archive (\cref{tab:rg-bb72}). At BB72 with joint XYZ decoding at $p=0.2\%$, it lowers the best budgeted fixed setting's LER per round from $2.68\times10^{-4}$ to $1.42\times10^{-4}$ (47\%) with fewer mean iterations. Joint decoding benefits more because its first leg is even more deterministic. On BB144 and the surface code, where non-random-$\gamma_0$ lanes already diverge, the same configuration fails the LER criterion (\cref{tab:diversity}).

\begin{table}[H]
\centering\small
\setlength{\tabcolsep}{3pt}
\caption{Prespecified minimum-weight random-$\gamma_0$ test on BB72: LER per round and reduction relative to the lowest-LER fixed setting within Relay-BP-1's mean-iteration budget. C2 is selected on the first row and tested unchanged on the subsequent rows. Because C2's random-$\gamma_0$ lanes are drawn at random, the first row gives the median over seven independent draws of those lanes on the same samples. Timing criteria and settings are specified in the text.}
\label{tab:rg-bb72}
\begin{tabular}{lrrrr}
\toprule
BB72 archive & Relay-BP-1 LER & Best fixed LER & C2 LER & Red.\ (\%)\\
\midrule
Separate $p=0.1\%$ (selection) & $6.86\times10^{-5}$ & $6.25\times10^{-5}$ & $5.68\times10^{-5}$ & 9.1\\
Separate $p=0.2\%$ & $1.10\times10^{-3}$ & $9.05\times10^{-4}$ & $7.86\times10^{-4}$ & 13.1\\
Joint $p=0.1\%$ & $2.14\times10^{-5}$ & $1.74\times10^{-5}$ & $9.84\times10^{-6}$ & 43.5\\
Joint $p=0.2\%$ & $3.68\times10^{-4}$ & $2.68\times10^{-4}$ & $1.42\times10^{-4}$ & 47.0\\
Joint $p=0.3\%$ & $2.44\times10^{-3}$ & $1.62\times10^{-3}$ & $1.11\times10^{-3}$ & 31.1\\
\bottomrule
\end{tabular}
\end{table}

\paragraph{Adaptive depth keeps $M=5$ accuracy at about two thirds of its mean cost.} AD20 was prespecified: it was fixed on three training archives and tested on 18 archives in 36 cases ($Q=4$ and 8), against fixed $(5,16,Q)$, with the criteria LER $\le1.10\times$ and mean iterations $\le0.75\times$. It passes 22 of 36: all eight BB144 cases (separate X/Z and joint XYZ decoding), BB288 at $p=0.3\%$, the surface code with separate X/Z decoding at $p=0.1$--$0.2\%$, and all six surface-code cases with joint XYZ decoding on Choi circuits. Where it passes, its LER is 0.99--1.07 times fixed $M=5$'s at 0.44--0.75 times the mean iterations (median 0.65). On the ASAP7 slow-corner cycle schedule (5.6 ns for BB separate X/Z decoding, 6.1 ns for BB joint XYZ decoding, 4.2 ns for surface code with separate X/Z decoding and 4.8 ns for surface code with joint XYZ decoding), the rule with non-random $\gamma_0$ was replayed in cycle order on 20 populations at $Q=4$ and 8. It stays within 1.10 times the LER of fixed $(5,16,Q)$ in 35 of 40 cases and there lowers mean decode time by 8--56\% (median 36\%). The five accuracy exceptions are four BB72 cases with joint XYZ decoding (1.26--1.57 times the LER), where wrong first answers often arrive fast, and BB144 with joint XYZ decoding ($p=0.2\%$, $Q=8$), a low-count population. Ten separate-decoding cases near threshold fail the \emph{iteration}-saving criterion even where their hardware mean time falls, because a sample escalates if either basis is slow. The hardware 99th-percentile time stays within 5\% of fixed $M=5$'s in every case: adaptive depth is a mean-latency and throughput tool, not a tail-latency tool.

\paragraph{Minimum-weight adaptive-depth policies move the frontier.} \Cref{tab:rg-all,fig:alg-tradeoff} combine adaptive depth with non-random $\gamma_0$ and random-$\gamma_0$ lane mixtures where available, using the minimum-weight selector throughout. These frontiers connect the nondominated scored configurations on matched samples. At BB72 with joint XYZ decoding at $p=0.2\%$, the advanced setting within Relay-BP-1's mean iterations lowers the best fixed-depth LER per round from $2.68\times10^{-4}$ to $1.25\times10^{-4}$ (53\% lower). It can also reach the fixed grid's minimum LER in fewer iterations where feasible; at BB288 with separate X/Z decoding at $p=0.4\%$ no scored advanced policy reaches that LER. Random $\gamma_0$ is most useful on BB72, while adaptive depth with non-random $\gamma_0$ also moves the frontiers for BB144 with joint XYZ decoding, BB288 with separate X/Z decoding and the surface code with joint XYZ decoding.

\begin{table}[H]
\centering\small
\setlength{\tabcolsep}{3pt}
\caption{Minimum-weight advanced configurations: LER per round within Relay-BP-1's mean iterations, iterations needed to reach the fixed-depth minimum LER, and minimum LER. Advanced includes adaptive depth with non-random $\gamma_0$ and mixtures with random-$\gamma_0$ lanes where scored. ``--'' means the advanced policies cannot reach the fixed-depth minimum LER. $\dagger$ marks the same-shot Choi re-decode.}
\label{tab:rg-all}
\resizebox{\linewidth}{!}{%
\begin{tabular}{llrrrrrrr}
\toprule
& & & \multicolumn{2}{c}{LER within $L(\BPone)$} & \multicolumn{2}{c}{Iterations to fixed minimum LER} & \multicolumn{2}{c}{Minimum LER}\\
\cmidrule(lr){4-5}\cmidrule(lr){6-7}\cmidrule(lr){8-9}
Code & Decoding & $p$ (\%) & fixed & advanced & fixed & advanced & fixed & advanced\\
\midrule
BB72 & sep & 0.1 & $6.2\times10^{-5}$ & $5.7\times10^{-5}$ & 41.2 & 11.8 & $4.8\times10^{-5}$ & $4.5\times10^{-5}$ \\
BB72 & joint & 0.1 & $1.7\times10^{-5}$ & $8.9\times10^{-6}$ & 59.2 & 34.4 & $6.5\times10^{-6}$ & $5.2\times10^{-6}$ \\
BB72 & sep & 0.2 & $9.0\times10^{-4}$ & $7.4\times10^{-4}$ & 39.9 & 38.4 & $6.0\times10^{-4}$ & $5.9\times10^{-4}$ \\
BB72 & joint & 0.2 & $2.7\times10^{-4}$ & $1.2\times10^{-4}$ & 110.2 & 39.8 & $1.1\times10^{-4}$ & $7.8\times10^{-5}$ \\
BB72 & joint & 0.3 & $1.6\times10^{-3}$ & $1.1\times10^{-3}$ & 144.2 & 56.4 & $9.3\times10^{-4}$ & $7.4\times10^{-4}$ \\
BB144 & sep & 0.2 & $1.8\times10^{-6}$ & $1.2\times10^{-6}$ & 168.7 & 74.0 & $1.0\times10^{-6}$ & $9.8\times10^{-7}$ \\
BB144 & sep & 0.3 & $4.5\times10^{-5}$ & $4.0\times10^{-5}$ & 441.4 & 286.1 & $2.9\times10^{-5}$ & $2.9\times10^{-5}$ \\
BB144 & joint & 0.3 & $5.5\times10^{-6}$ & $4.2\times10^{-6}$ & 622.9 & 588.5 & $3.0\times10^{-6}$ & $3.0\times10^{-6}$ \\
BB144 & joint & 0.4 & $5.3\times10^{-5}$ & $4.9\times10^{-5}$ & 1307.6 & 1286.6 & $3.6\times10^{-5}$ & $3.6\times10^{-5}$ \\
BB288 & sep & 0.3 & $3.6\times10^{-8}$ & $2.5\times10^{-8}$ & 311.0 & 115.8 & $2.1\times10^{-8}$ & $2.1\times10^{-8}$ \\
BB288 & sep & 0.4 & $2.0\times10^{-6}$ & $1.7\times10^{-6}$ & 642.8 & -- & $1.7\times10^{-6}$ & $1.7\times10^{-6}$ \\
BB288 & sep & 0.5 & $1.5\times10^{-4}$ & $1.4\times10^{-4}$ & 3557.9 & 647.4 & $1.5\times10^{-4}$ & $1.4\times10^{-4}$ \\
Surface & sep & 0.1 & $5.5\times10^{-8}$ & $5.2\times10^{-8}$ & 19.6 & 7.8 & $3.9\times10^{-8}$ & $3.9\times10^{-8}$ \\
Surface & sep & 0.2 & $4.2\times10^{-6}$ & $3.3\times10^{-6}$ & 96.1 & 42.9 & $2.8\times10^{-6}$ & $2.7\times10^{-6}$ \\
Surface & sep & 0.3 & $4.8\times10^{-5}$ & $4.2\times10^{-5}$ & 375.0 & 212.0 & $3.4\times10^{-5}$ & $3.4\times10^{-5}$ \\

Surface & joint & 0.3 & $8.7\times10^{-6}$ & $6.7\times10^{-6}$ & 508.8 & 178.2 & $5.7\times10^{-6}$ & $5.6\times10^{-6}$ \\
Surface$^\dagger$ & sep & 0.4 & $2.6\times10^{-4}$ & $2.4\times10^{-4}$ & 254.3 & 143.9 & $2.2\times10^{-4}$ & $2.0\times10^{-4}$ \\
Surface & joint & 0.4 & $5.1\times10^{-5}$ & $4.1\times10^{-5}$ & 404.8 & 92.9 & $3.9\times10^{-5}$ & $3.3\times10^{-5}$ \\
Surface$^\dagger$ & sep & 0.5 & $8.3\times10^{-4}$ & $8.2\times10^{-4}$ & 402.5 & 216.1 & $7.5\times10^{-4}$ & $7.1\times10^{-4}$ \\
Surface & joint & 0.5 & $1.9\times10^{-4}$ & $1.7\times10^{-4}$ & 1685.3 & 195.6 & $1.7\times10^{-4}$ & $1.6\times10^{-4}$ \\
 
\bottomrule
\end{tabular}}
\end{table}

\section{Data inventory}\label{app:data}

\paragraph{Decoder iteration limits.} The first leg runs at most 80 BP
iterations, later legs at most 60, and trajectories run up to 601 legs,
the initial leg plus 600 later legs (301 legs for the surface code at $M=1$).

\paragraph{Replay and stopping protocol.} For every shot, 16 indexed
trajectories are recorded up to five convergences or the leg cap.
Any $(M,K,Q)$ is a pure function of these traces: $M$ takes a prefix of
each lane, $K$ the first $K$ lanes, and $Q$ a prefix of the arrival order.
The usual advanced grid includes non-random-$\gamma_0$-only and fixed-depth
endpoints; BB72 with joint XYZ decoding at $p=0.3\%$ uses 17 thresholds rather than 32.
The mixed-lane grid was scored on 16{} archives (one at surface distance 7,
outside the main population set), and additional non-random-$\gamma_0$
adaptive replays supply same-shot scores where the grid is absent.
Every fixed-depth replay reproduces the independently merged counters
of the 45 power-of-two settings exactly. Settings share shots and
memory-strength draws, so their differences come only from policy.
Collection uses a prespecified error-event stopping rule or a sample
cap; the source archives retain the exact stopping rule, sample sizes
and error numerators.

\paragraph{Tail iteration replay.} \Cref{fig:alg-p99} uses saved
critical-path iteration histograms and minimum-weight LER scores on
matching archives, not the ASAP7 timing model. BB72 and BB144
use exact integer p99.
For BB288 with separate X/Z decoding at $p=0.3\%$, the matched replay
contains fixed-depth and non-random-$\gamma_0$ adaptive points. Its
two seed-domain histograms are pooled before quantile calculation; bins
above 64 iterations are about 2\% wide, so the plotted p99 is each
bin's inclusive upper edge with a lower bound indicated. All fixed
settings reproduce the archived accuracy scores and mean iterations. Surface code with joint XYZ decoding
$p=0.3\%$ uses the same binned convention with its matched
scores. Its adaptive settings use non-random
$\gamma_0$ only; all fixed-depth rates and mean iterations match the
paper's accuracy snapshot.

\begin{table}[H]
\centering\small
\caption{Populations and minimum fixed-depth LER per round. The surface-code studies with separate X/Z decoding at $p=0.1$--$0.3\%$ use independent memory circuits; rows marked $\dagger$ re-decode a prefix of the joint Choi samples.}
\label{tab:inventory}
\begin{tabular}{@{}llrr@{}}
\toprule
Code & Decoding & $p$ (\%) & Min.\ fixed LER\\
\midrule
BB72 & sep & 0.1 & $4.8{\times}10^{-5}$ \\
BB72 & joint & 0.1 & $6.5{\times}10^{-6}$ \\
BB72 & sep & 0.2 & $6.0{\times}10^{-4}$ \\
BB72 & joint & 0.2 & $1.1{\times}10^{-4}$ \\
BB72 & joint & 0.3 & $9.3{\times}10^{-4}$ \\
BB144 & sep & 0.2 & $1.0{\times}10^{-6}$ \\
BB144 & joint & 0.2 & $8.8{\times}10^{-8}$ \\
BB144 & sep & 0.3 & $2.9{\times}10^{-5}$ \\
BB144 & joint & 0.3 & $3.0{\times}10^{-6}$ \\
BB144 & joint & 0.4 & $3.6{\times}10^{-5}$ \\
BB288 & sep & 0.3 & $2.1{\times}10^{-8}$ \\
BB288 & sep & 0.4 & $1.7{\times}10^{-6}$ \\
BB288 & sep & 0.5 & $1.5{\times}10^{-4}$ \\
BB288 & joint & 0.5 & $8.2{\times}10^{-6}$ \\
Surface & sep & 0.1 & $3.9{\times}10^{-8}$ \\
Surface & sep & 0.2 & $2.8{\times}10^{-6}$ \\
Surface & joint & 0.2 & $3.4{\times}10^{-7}$ \\
Surface & sep & 0.3 & $3.4{\times}10^{-5}$ \\

Surface & joint & 0.3 & $5.7{\times}10^{-6}$ \\
Surface & sep$^\dagger$ & 0.4 & $2.2{\times}10^{-4}$ \\
Surface & joint & 0.4 & $3.9{\times}10^{-5}$ \\
Surface & sep$^\dagger$ & 0.5 & $7.5{\times}10^{-4}$ \\
Surface & joint & 0.5 & $1.7{\times}10^{-4}$ \\
 
\bottomrule
\end{tabular}
\end{table}

\end{document}